\documentclass[12pt]{article}
\usepackage{amsthm,amsmath,amsfonts,amssymb,mathtools,bm,bbm,mathabx,tikz}
\usepackage[boxed, ruled, lined, linesnumbered]{algorithm2e}
\usepackage{graphicx}
\usepackage{enumerate}
\usepackage{natbib}
\usepackage{url} % not crucial - just used below for the URL 
\usepackage{xr-hyper}
\usepackage{booktabs,multirow}
\RequirePackage[colorlinks,citecolor=blue,urlcolor=blue]{hyperref}
\usepackage[nameinlink]{cleveref}

\newcommand{\blind}{1}

\theoremstyle{plain}
\newtheorem{thm}{Theorem}
\numberwithin{thm}{section}

\newtheorem{lem}{Lemma}
\numberwithin{lem}{section}

\newtheorem{prop}{Proposition}
\numberwithin{prop}{section}

\newtheorem{cor}{Corollary}
\numberwithin{cor}{section}

\numberwithin{claim}{section}

\theoremstyle{remark}
\newtheorem{ass}{Assumption}

\newtheorem{defn}{Definition}
\numberwithin{defn}{section}

\newtheorem{rem}{Remark}
\numberwithin{rem}{section}

\Crefname{ass}{Assumption}{Assumptions}
\Crefname{prop}{Proposition}{Propositions}
\Crefname{section}{Section}{Sections}
\Crefname{appendix}{Appendix}{Appendices}
\Crefname{cor}{Corollary}{Corollaries}
\Crefname{lem}{Lemma}{Lemmas}
\Crefname{rem}{Remark}{Remarks}
\Crefname{example}{Example}{Examples}
\Crefname{thm}{Theorem}{Theorems}

\DeclareMathOperator*{\argmin}{arg min}

\DeclareMathOperator{\Vect}{vec}

\DeclareMathOperator{\cov}{cov}

\DeclareMathOperator{\diag}{diag}

\DeclareMathOperator{\dom}{dom}
\DeclareMathOperator{\dist}{dist}

\newlength{\dhatheight}

\makeatother

\begin{document}

\def\spacingset#1{\renewcommand{\baselinestretch}%
{#1}\small\normalsize} \spacingset{1}

%%%%%%%%%%%%%%%%%%%%%%%%%%%%%%%%%%%%%%%%%%%%%%%%%%%%%%%%%%%%%%%%%%%%%%%%%%%%%%

\if1\blind
{
  \title{\bf High-Dimensional Matrix Autoregressions: A Unified Framework for Structured Regularization}
  \author{Yuchen Xu
 % \thanks{
 %   The authors gratefully acknowledge \textit{please remember to list all relevant funding sources in the version that gives all author information}}\hspace{.2cm}
    \\
    University of California, Los Angeles\\
    Partha Sarkar\\
    Florida State University\\
    Kshitij Khare\\
    University of Florida\\
    and \\
    George Michailidis \\
    University of California, Los Angeles}
  \maketitle
} \fi

\if0\blind
{
  \bigskip
  \bigskip
  \bigskip
  \begin{center}
    {\LARGE\bf High-Dimensional Matrix Autoregressions: A Unified Framework for Structured Regularization}
\end{center}
  \medskip
} \fi

%\bigskip
\begin{abstract} 
\noindent While vector autoregressions (VARs) effectively capture lead-lag relationships among time series, they suffer from severe parameter proliferation in high-dimensional settings. This issue is particularly acute for matrix-variate data tracking multiple variables across numerous entities. Naively vectorizing these inherently two-way data obscures their underlying structural relationships, rendering estimation both statistically and computationally inefficient. The bilinear Matrix Autoregressive (MAR) model addresses this by preserving the intrinsic matrix structure, thereby substantially reducing the effective number of parameters. Imposing additional structural constraints, such as sparsity or low-rankness, further enhances parsimony but leads to a nonconvex optimization problem with significant computational and statistical challenges. To address these issues, we develop a novel two-stage estimation procedure for regularized MAR models. The method first constructs high-quality initial estimators and subsequently refines them via an alternating least squares algorithm. We establish rigorous theoretical guarantees for the resulting estimators under high-dimensional scaling, demonstrating that the final error decomposes into computational and statistical components. Notably, the statistical error matches the performance of a global-minimizing oracle. Finally, the empirical performance of the proposed method is illustrated through extensive simulation studies and an application to macroeconomic indicators from Eurozone economies.
\end{abstract}

\noindent%
{\it Keywords:} Biconvex optimization, statistical guarantees, high-dimensional scaling
\vfill

\newpage
\spacingset{1.8} % DON'T change the spacing!

\section{Introduction}\label{sec:intro}

Vector autoregressions (VARs) are widely used for modeling dynamic interdependencies among multiple time series, with broad applications across macroeconomics \citep{kilian2017structural}, functional genomics \citep{michailidis2013autoregressive}, and neuroscience/neuroimaging \citep{seth2015granger,aslan2024granger}. In high-dimensional settings where the number of time series can exceed the available time points, regularized estimation techniques have been developed to improve parameter estimation. These include approaches imposing sparsity \citep{basu2015,melnyk2016estimating,kock2015oracle,kastner2020,medeiros2016ℓ1}, group sparsity \citep{billio2019bayesian,ghosh2019high}, or low-rank structure \citep{basu2019,wang2024}, along with theoretical analyses of their consistency and inferential properties under high-dimensional scaling  \citep{basu2024high,krampe2023structural}.

Increasingly, modern applications feature multivariate time series measured across \textit{related entities}, such as countries in macroeconomic analyses or participants in neuroscience studies. These datasets typically comprise $p$ variables observed over $T$ time points across $q$ entities. As noted by \cite{chen2021}, such data exhibits a rich two-way dependence: indicators of the same type (e.g., interest rates) often correlate across countries, while different indicators within a specific country co-evolve. This dual dependence naturally gives rise to \textit{matrix variate} time series.

A straightforward but naive approach is to vectorize the data matrix at each time point and fit a standard VAR model. However, this flattening obscures the inherent structural relationships among variables and entities and leads to a rapid growth in the number of parameters (e.g., $p^2q^2$ parameters in a lag-1 VAR), thereby degrading estimation and predictive performance. A more principled strategy is to treat the data as a panel time series and employ panel VAR models, which substantially reduces the parameter count to $qp^2$ or fewer—depending on the imposed constraints—while effectively capturing both shared patterns across entities and entity-specific dynamics. Existing approaches achieve this through various mechanisms: decomposing transition matrices into common and idiosyncratic components \citep{canova2013}, employing group and fused penalties \citep{skripnikov2019joint,skripnikov2019regularized}, or a scalable low-rank basis paired with sparse idiosyncratic components \citep{xu2025}, or utilizing sparse and group-sparse Bayesian priors \citep{koop2016model,chakraborty2025bayesian}. 

Another line of work retains the matrix structure of the data and adopts a \textit{bilinear} model \citep{chen2021} extending multivariate bilinear regression to time series. The lag-1 \textit{Matrix Autoregressive Model} is given by
\begin{equation}\label{eq:MAR}
    X_t=AX_{t-1}B'+\epsilon_t,
\end{equation}
where $X_t$ is a $p\times q$ matrix contains the variables-entities data at time $t$, $A$ a $p\times p$ coefficient matrix capturing variable relationships, $B$ a $q\times q$ coefficient matrix capturing entity relationships and $\epsilon_t$ a $p\times q$ error matrix term. This formulation drastically reduces the number of parameters to $p^2+q^2$. Under a conventional large-$T$ asymptotic framework, \citet{chen2021} treat $A$ and $B$ as fixed coefficient matrices and establish their consistency and asymptotic normality. Subsequent work has explored regularized extensions of this framework. \citet{jiang2024} studied the setup in \eqref{eq:MAR} under banded or sparse assumptions, deriving sub-optimal consistency rates for estimation errors. Alternatively, \citet{wu2025} proposed a structural MAR-type model, characterized by an additive, high-dimensional sparse coefficient matrix in its vectorized form, where the underlying structure is learned directly from the data. Finally, \citet{ghosh2025} examined separable additive models (see \eqref{eq:additive_mar} in \autoref{sec:ext}) featuring low-rank plus sparse coefficient matrices, establishing finite-sample error bounds.

As noted in \citet{chen2021}, additional constraints can be imposed to achieve a greater reduction in the number of parameters. For instance, both $A$ and $B$ may be assumed to be sparse and estimated using an $\ell_1$ regularized objective function. Beyond parameter identifiability considerations discussed in \citet{chen2021}, several additional technical challenges arise. Chief among these is the \textit{biconvexity} of the optimization problem, which unlike standard convex estimation, presents dual challenges. Computationally, designing an algorithm with convergence guarantees to the true model parameters, and statistically obtaining theoretical guarantees for the resulting estimator.

The key contributions of this paper are threefold. 
First, we introduce a highly general two-stage estimation framework capable of accommodating diverse structural regularizations for $A$ and $B$, including sparsity, group sparsity, low-rankness, and their combinations (see \autoref{sec:algo} and \autoref{algo:alt_opt}). This procedure computes high-quality initial estimates (see \autoref{prop:init_consistent}) that are subsequently refined via an alternating least squares algorithm. Second, under mild regularity conditions, we establish rigorous theoretical guarantees for these estimators in the high-dimensional regime ($p,q,T \to \infty$). We establish that the second-stage refinement achieves a strictly improved estimation rate relative to the initialization (see \autoref{prop:contract}). Crucially, the final estimation error (see \autoref{thm:unified_consist}) cleanly decomposes into a computational error, arising from the non-convex nature of the regularized objective function, and a statistical error (see \Cref{cor:sparse,cor:low_rank,cor:mixed}). Notably, this statistical error perfectly matches the performance of an idealized ``oracle'' procedure (see \Cref{lem:sparse_oracle,lem:low_rank_oracle,lem:mixed_oracle}) capable of attaining the global minimizer. Third, we establish the first set of oracle rates for the regularized MAR model (\Cref{lem:sparse_oracle,lem:low_rank_oracle,lem:mixed_oracle}), which constitutes a significant theoretical contribution. Unlike prior works focused on independent observations, our analysis navigates the structural and probabilistic complexities of temporal dependence in bilinear models. Controlling these stochastic fluctuations and establishing uniform curvature in a matrix-valued, time-dependent setting requires a substantial departure from traditional oracle proof techniques.

The remainder of this paper is organized as follows. \autoref{sec2} introduces the structured regularized MAR model, the two-stage estimation algorithm, and its convergence guarantees. \autoref{sec:consistency} establishes statistical properties under high-dimensional scaling, while \autoref{sec:oracle} derives the error bounds for an idealized oracle estimator. Notably, we demonstrate that the error of our practical procedure decomposes into a computational term and a statistical term, the latter of which matches the oracle rate. \autoref{sec:simu} and \autoref{sec:app} evaluate the algorithm's performance on synthetic data and Eurozone macroeconomic indicators, respectively. Finally, \autoref{sec:conc} concludes.

\noindent
\textbf{Notation.} Let $e_i$ denote the $i$-th standard basis vector and $I_n$ the $n \times n$ identity matrix. For a matrix $X$, its transpose is denoted by $X'$, its $(i,j)$-th entry by $X_{i,j}$, and its column-wise vectorization by $\Vect(X)$. For a square matrix $X$, $\diag(X)$ represents the vector of its diagonal elements, and $\rho(X)$ its spectral radius. When $X$ is symmetric or Hermitian, $\Lambda_{\min}(X)$ and $\Lambda_{\max}(X)$ denote its eigenvalues with minimum and maximum magnitudes, respectively. We define the following matrix norms: the spectral norm $\|X\| = \|X\|_2$, the elementwise $\ell_1$-norm $\|X\|_1 = \sum_{i,j} |X_{i,j}|$, the elementwise $\ell_\infty$-norm $\|X\|_\infty = \max_{i,j} |X_{i,j}|$, and the $\ell_0$-norm $\|X\|_0$, which counts the number of nonzero entries in $X$. The operators $\mathbb{E}$, $\mathbb{V}$, and $\cov$ denote the expectation, variance, and covariance, respectively. Standard big-$O$ and little-$o$ orders are denoted by $O(\cdot)$ and $o(\cdot)$. For two sequences $\{x_n\}_{n\geq 1}$ and $\{y_n\}_{n\geq 1}$, we write $x_n \succsim y_n$ (resp.\ $x_n \precsim y_n$) if there exists an absolute constant $c>0$ such that $x_n \ge c\,y_n$ (resp.\ $x_n \le c\,y_n$) for all sufficiently large $n$. We write $x_n \asymp y_n$ if both $x_n \succsim y_n$ and $x_n \precsim y_n$ hold, and $x_n \gg y_n$ to indicate $y_n = o(x_n)$.

\section{Model Setup and Parameter Estimation Algorithm}\label{sec2}

We consider the lag-1 MAR model in \eqref{eq:MAR}
with $\mathbb{E}[E_t] = 0, ~ \cov(\Vect(E_t)) = \Sigma_q \otimes \Sigma_p$.
The noise matrices $E_t$ are assumed to be Gaussian and independent across time. 

For clarity of exposition, we focus on the lag-1 MAR model, which captures the core concepts without introducing excessive notation. Extensions to higher-order lags, as well as related formulations incorporating multiple bilinear components, such as
%\begin{equation}\label{eq:mar_multi_term}
$X_t = A_1 X_{t-1} B_1' + \cdots + A_d X_{t-1} B_d' + E_t$,
%\end{equation}
follow analogously and are discussed in \autoref{sec:ext}.
To ensure the stability (stationarity) of the model in \eqref{eq:MAR}, we impose the following standard assumption:
\begin{ass}\label{ass:stationary}
    The MAR model \eqref{eq:MAR} satisfies $\rho(A)\,\rho(B) < 1$, where $\rho(\cdot)$ denotes the spectral radius of its matrix argument.
\end{ass}

\subsection{Estimation Procedure} \label{sec:algo}

We estimate the model parameters $A$ and $B$ by minimizing the regularized objective function
\begin{equation}\label{eq:obj_func}
    g(A, B)  = f(A, B) + \lambda_A P_A(A) + \lambda_B P_B(B),\\
\end{equation}
where $f(A, B) = \frac{1}{2T} \sum_{t=1}^T \|X_t - A X_{t-1} B'\|_F^2$ is the empirical least squares loss. The penalty functions $P_A(\cdot)$ and $P_B(\cdot)$ are assumed to be convex, decomposable with respect to appropriate subspaces (detailed below), and positively homogeneous (i.e., $P(aZ) = aP(Z)$ for any $a > 0$). Specifically, we focus on \textit{three} penalty choices: the lasso and group lasso to induce (structured) sparsity, and the nuclear norm to promote low-rank solutions. 

For the group lasso penalty, we partition the entries of $A$ into $K_A$ non-overlapping groups $G_k^A \subseteq [p] \times [p]$. Letting $m_k^A = |G_k^A|$ denote the size of the $k$-th group and $m_A = \max_k m_k^A$ the maximum group size, the penalty is defined as
$P_A(A) = \|A\|_{2,1} = \sum_{k=1}^{K_A} \sqrt{m_k^A} \|A_{G_k^A}\|_F.$
An analogous formulation applies to the matrix $B$.

Our proposed algorithm proceeds in two stages. First, we compute provably consistent initial estimates of $A$ and $B$ that are statistically guaranteed to reside close to the true model parameters. Second, we systematically refine these initializations to enhance their overall accuracy and convergence rates.

\noindent
\textbf{Stage 1: Obtain initial estimates ($\hat{A}_0$, $\hat{B}_0$).}

The MAR model \eqref{eq:MAR} can be equivalently expressed in vectorized form as 
\begin{equation}
    \mathrm{vec}(X_t) = C \, \mathrm{vec}(X_{t-1}) + \mathrm{vec}(E_t), \quad 
    C = B \otimes A \in \mathbb{R}^{pq \times pq}.
\end{equation}
Our goal is to compute structured initial estimates of $A$ and $B$ by exploiting the Kronecker product structure of $C$. This is achieved in two steps:

\noindent
\textbf{Step 1: Estimating $C$} by solving the penalized optimization problem:
\begin{equation}\label{eq:init_C}
    \widehat{C} = \argmin_C \left\{ \frac{1}{T} \sum_{t=1}^T \| \mathrm{vec}(X_t) - C \, \mathrm{vec}(X_{t-1}) \|_2^2 + \lambda_C P_C(C) \right\},
\end{equation}
where $P_C(C)$ is an appropriate penalty function tailored to the desired structure of $C$. 

\noindent
\textbf{Step 2: Nearest Kronecker Product (NKP) Approximation } \citep{vanloan1993} to extract the factor matrices from $\widehat{C}$, which solves: 
\begin{equation}\label{eq:init_AB}
    (\hat{A}_0, \hat{B}_0) = \argmin_{A, B} \|\widehat{C} - B \otimes A\|_F^2.
\end{equation}
Because the Kronecker product representation is only identifiable up to a scalar multiplication—i.e., $B \otimes A = (cB) \otimes (A/c)$ for any $c \neq 0$—we impose a normalization constraint to ensure uniqueness. For instance, we can enforce
$\frac{\|\hat{A}_0\|_F}{\|\hat{B}_0\|_F} = \sqrt{\frac{p \kappa_A^2}{q \kappa_B^2}}$ (see Remark~\ref{choice_of_kappa}), or apply an alternative scaling condition.

\noindent
\textit{Hard Thresholding (Optional).} To further sparsify the initial estimates, one may apply hard or soft thresholding to the entries or singular values of $\hat{A}_0$ and $\hat{B}_0$. This is operationalized by subtracting matrices $\delta_A$ and $\delta_B$ that satisfy $P_A^*(\delta_A) \le c_A$ and $P_B^*(\delta_B) \le c_B$, respectively. Guidance on threshold selection is detailed in \autoref{prop:init_consistent}.

\noindent
\textbf{Stage 2: Obtaining Refined Estimates $\hat{A}$ and $\hat{B}$ via Alternating Least Squares.}

To refine the initial parameter estimates, we employ an alternating regularized least squares algorithm. At each iteration $k$, the estimates are updated by alternately fixing one parameter matrix and optimizing the regularized objective with respect to the other:
\begin{equation}\label{eq:als}
\hat{A}_{k+1} = \argmin_A \left\{ f(A, \hat{B}_k) + \lambda_A P_A(A) \right\}, \ \hat{B}_{k+1} = \argmin_B \left\{ f(\hat{A}_{k+1}, B) + \lambda_B P_B(B) \right\}.
\end{equation}
These optimization \textit{subproblems are convex} and can be efficiently solved using proximal gradient descent. The complete procedure is summarized in Algorithm \ref{algo:alt_opt}.
\begin{algorithm}[htb]
    \caption{Two-Stage Penalized Estimation for MAR Model }\label{algo:alt_opt}
    \KwIn{Data $\{X_t\}_{t=1}^T$; regularization parameters $\lambda_A, \lambda_B, \lambda_C$.}
    \KwOut{Final refined estimates $(\hat{A}, \hat{B})$.}
    Compute the marginal variance matrix $\Omega \in \mathbb{R}^{p \times q}$, where $\Omega_{ij} = \mathbb{V}[(X_t)_{i,j}]$.\\
    Calculate the leading singular value $d$ of $\Omega$ and its corresponding left and right singular vectors, $u \in \mathbb{R}^p$ and $v \in \mathbb{R}^q$.\\
    Normalize the data: $X_t \leftarrow \frac{1}{d} \diag(u)^{-1} (X_t - \mathbb{E}[X_t]) \diag(v)^{-1}$.\\
    Obtain initial estimates $(\hat{A}_0, \hat{B}_0)$ by solving the vectorized problem \eqref{eq:init_C} for $\widehat{C}$ and applying the NKP approximation \eqref{eq:init_AB}.\\
    Initialize $k = 0$.\\
    \While{convergence criteria are not met}{
        Update $\hat{A}_{k+1} = \argmin_A \left\{ f(A, \hat{B}_k) + \lambda_A P_A(A) \right\}$.\\
        Update $\hat{B}_{k+1} = \argmin_B \left\{ f(\hat{A}_{k+1}, B) + \lambda_B P_B(B) \right\}$.\\
        $k \leftarrow k+1$.\\
    }
    Reverse the normalization to compute the final estimates: $\hat{A} = \diag(u)^{-1} \hat{A}_k \diag(u)$ and $\hat{B} = \diag(v)^{-1} \hat{B}_k \diag(v)$.\\
    \Return $(\hat{A}, \hat{B})$
\end{algorithm}

\subsection{Algorithmic Convergence Guarantees}

Because the joint objective function is inherently \textit{biconvex}, global convergence of the alternating algorithm is not guaranteed a priori. Establishing it requires careful structural assumptions on both the parameter spaces and the underlying data-generating process. Our strategy is to first formalize the geometric complexity of the (group) sparse and low-rank parameter spaces using a unified notion of subspace compatibility. We then introduce regularity conditions that guarantee sufficient descent and control of the subgradients along the iterates, which collectively ensure that the algorithm converges to a stationary point.

We first recall a fundamental concept from \citet{negahban2012} that unifies the theoretical treatment of (group) sparse and low-rank structures.

\begin{defn}\label{def:scc}
    The \textit{Subspace Compatibility Constant} of a subspace $\mathcal{S}$ with respect to a norm $P$ is defined as
    $$ \Psi(\mathcal{S}, P) \coloneqq \sup_{X \in \mathcal{S} \setminus \{0\}} \frac{P(X)}{\|X\|_F}. $$
\end{defn}

Next, we restrict the true parameters $(\bar{A}, \bar{B})$ and their corresponding estimates $(\hat{A}_k, \hat{B}_k)$ to bounded subspaces that satisfy this compatibility condition.

\begin{ass}\label{ass:parspace}
    There exist constants $\kappa_A > 0$ and $\kappa_B > 0$ such that $\kappa \coloneqq \kappa_A \kappa_B = O(1)$ and 
    $$ \min(\kappa_A^2 p, \kappa_B^2 q) \succsim \min(p, q). $$
    The true parameters and their estimates lie in bounded subspaces $\mathcal{S}_A \times \mathcal{S}_B$, satisfying:
    $$ \forall \ A \in \mathcal{S}_A \subseteq \mathbb{R}^{p \times p}: \quad \|A\| \le \kappa_A, \quad \Psi(\mathcal{S}_A, P_A) \le \Psi_A, $$
    $$ \forall \ B \in \mathcal{S}_B \subseteq \mathbb{R}^{q \times q}: \quad \|B\| \le \kappa_B, \quad \Psi(\mathcal{S}_B, P_B) \le \Psi_B, $$
    where the compatibility constants are strictly controlled:
    $$ 0 < \Psi_A \ll \Psi(\mathbb{R}^{p \times p}, P_A), \qquad 0 < \Psi_B \ll \Psi(\mathbb{R}^{q \times q}, P_B). $$
    Further, there exists a constant $\psi > 0$ such that the true parameters satisfy:
    $$ \|\bar{A}\|_F^2 \ge \psi \kappa_A^2 p, \qquad \|\bar{B}\|_F^2 \ge \psi \kappa_B^2 q. $$
\end{ass}

\begin{rem}
    Examples of penalties $P_X$ and their corresponding subspace compatibility constants $\Psi_X$ include: \\
    $\bullet$  If $\mathcal{S}_X$ is $s$-sparse and $P_X$ is the lasso penalty, then $\Psi_X = \sqrt{s}$. \\
    $\bullet$  If $\mathcal{S}_X$ is group-sparse with at most $g$ active groups of size at most $m$, and $P_X$ is the group lasso penalty, then $\Psi_X = \sqrt{mg}$. \\
     $\bullet$  If $\mathcal{S}_X$ consists of matrices of rank at most $r$, and $P_X$ is the nuclear norm, then $\Psi_X = \sqrt{r}$.
\end{rem}

\begin{rem}\label{choice_of_kappa}
    The spectral bound $\|A \otimes B\| \le \kappa = O(1)$ imposed in \autoref{ass:parspace} guarantees that $\rho(A)\rho(B) = O(1)$, which seamlessly aligns with the stability condition detailed in \autoref{ass:stationary}. While $\kappa_A$ and $\kappa_B$ are typically treated as absolute constants, optimizing for a perfectly balanced Hessian (i.e., the curvature of the objective function is roughly equal across all parameter dimensions) motivates the specific choices:
    $$\kappa_A = (q/p)^{1/4}, \qquad \kappa_B = (p/q)^{1/4}.$$
    Under this scaling, we achieve the symmetric relation $\kappa_A^2 p = \kappa_B^2 q = \sqrt{pq}$. Moreover, the descent property (see \autoref{prop:suff_desc}) of the alternating procedure (\autoref{algo:alt_opt}) ensures that the estimator sequence remains strictly confined to the compact level set
    $$\{(A,B) : g(A,B) \le g(\hat{A}_0, \hat{B}_0)\},$$
    thereby providing a natural, algorithmic justification for the assumed boundedness of the parameter space.
\end{rem}

\noindent
Next, we introduce assumptions that control the behavior of the sample Gram matrix and the mixed covariance matrices. To this end, we define the true marginal covariance matrix $\Gamma$, the sample Gram matrix $\hat{\Gamma}$, and the sample cross-covariance matrix $\hat{\Xi}$ as follows:
$$ \Gamma = \cov[\Vect(X_t)], \qquad \hat{\Gamma} = \frac{1}{T}\sum_{t=1}^T \Vect(X_{t-1})\Vect(X_{t-1})', \qquad \hat{\Xi} = \frac{1}{T}\sum_{t=1}^T \Vect(E_t)\Vect(X_{t-1})'. $$
\begin{ass}\label{ass:bound_const}
    There exists a constant $\gamma > 0$ such that the spectral norms of the covariance matrices are uniformly bounded:
    $ \|\Gamma\| \le \gamma, \ \|\hat{\Gamma}\| \le \gamma, \ \|\hat{\Xi}\| \le \gamma.$
\end{ass}

\begin{rem}
    The constant $\gamma$ uniformly bounds the spectral norms of the population covariance $\Gamma$ and its sample counterpart $\hat{\Gamma}$. Further, because the innovation $E_t$ is independent of the past $X_{t-1}$, the cross-covariance $\hat{\Xi}$ has expectation zero. Standard concentration inequalities for stable VAR processes (see, e.g., \citealt[Proposition 2.4]{basu2015}) guarantee that these empirical bounds hold with high probability.
\end{rem}

To guarantee the tractability of the biconvex subproblems and ensure sufficient descent during the alternating updates, we require a Restricted Strong Convexity (RSC) condition tailored to our Kronecker-structured parameter space.
\begin{ass}\label{ass:RSC}
(RSC) There exists a constant $\alpha > 0$ such that for any $\Delta \in \mathbb{R}^{pq \times pq}$ with $\|\Delta\|_0 \precsim s_A s_B$, we have:
$$ \left\|\frac{1}{T}\sum_{t=1}^T \Delta \Vect(X_{t-1})\right\|_2^2 \ge \alpha \gamma \|\Delta\|_F^2. $$
Moreover, for any $\Delta_p, A \in \mathcal{S}_A$ and $\Delta_q, B \in \mathcal{S}_B$, the individual factor matrices satisfy:
$$ \left\|\frac{1}{T}\sum_{t=1}^T \Delta_p X_{t-1} B'\right\|_F^2 \ge \alpha \gamma \kappa_B^2 q \|\Delta_p\|_F^2, \quad \left\|\frac{1}{T}\sum_{t=1}^T A X_{t-1} \Delta_q'\right\|_F^2 \ge \alpha \gamma \kappa_A^2 p \|\Delta_q\|_F^2. $$
\end{ass}

\begin{rem}
The RSC condition in \autoref{ass:RSC} effectively bounds the quadratic form of the sample covariance from below. Specifically, noting that 
$$ \frac{1}{T}\sum_{t=1}^T \|A X_{t-1} B'\|_F^2 = \operatorname{tr}\!\left[ (B'B \otimes A'A) \hat{\Gamma} \right], $$
the expression when viewed as a function of $A$ is lower-bounded by 
$\Lambda_{\min}\!\big((B \otimes I_p)\hat{\Gamma}(B' \otimes I_p)\big) \|A\|_F^2$. 
Consequently, \autoref{ass:RSC} enforces that the sample covariance behaves like a strongly convex function when restricted to sparse, Kronecker-structured perturbations.
\end{rem}

Since the objective in \eqref{eq:obj_func} is non-convex, establishing the convergence of \autoref{algo:alt_opt} requires a careful treatment of the alternating updates. The following theorem characterizes the global convergence behavior of the resulting iterate sequence.

\begin{thm}\label{thm:converge}
Under \Cref{ass:stationary,ass:parspace,ass:bound_const,ass:RSC}, the sequence of iterates $\{(\hat{A}_k, \hat{B}_k)\}_{k \ge 0}$ produced by \autoref{algo:alt_opt} converges to a joint stationary point $(\hat{A}, \hat{B})$ of the regularized objective function \eqref{eq:obj_func}.
\end{thm}

The proof of this result hinges on the fact that the RSC of the subproblems guarantees a sufficient decrease in the objective value at each iteration of the alternating procedure.

\textcolor{red}{Is it Assumptions 1 to 4, or 1 AND 4?}\textcolor{blue}{1 to 4, updated.}
\begin{prop}\label{prop:suff_desc}
\textcolor{blue}{Under the Assumptions of \Cref{thm:converge}}
\textcolor{red}{Under \Cref{ass:stationary,ass:parspace,ass:bound_const,ass:RSC}}, there exists a constant $c > 0$ such that for all $k \ge 0$, the sequence of iterates satisfies the following descent property:
$$ g(\hat{A}_k, \hat{B}_k) - g(\hat{A}_{k+1}, \hat{B}_{k+1}) \ge c \left( \|\hat{A}_k - \hat{A}_{k+1}\|_F^2 + \|\hat{B}_k - \hat{B}_{k+1}\|_F^2 \right). $$
\end{prop}

Given that the objective function $g(A, B)$ is bounded from below, \autoref{prop:suff_desc} ensures that the sequence of objective values converges and that the successive difference between iterates vanishes. To establish that this limit corresponds to a stationary point, we next provide bounds on the subgradients of the objective at each iterate.

\begin{prop}\label{prop:subgrad}
\textcolor{blue}{Under the Assumptions of \Cref{thm:converge}}
\textcolor{red}{Under \Cref{ass:stationary,ass:parspace,ass:bound_const}}, there exists a constant $c > 0$ such that for any $k \ge 0$, the subgradients of the objective function \eqref{eq:obj_func} satisfy:
\begin{equation*}
\begin{aligned}
    \exists \, \hat{\xi}_{k+1}^A \in \partial_A g(\hat{A}_{k+1}, \hat{B}_{k+1}) \quad &\text{s.t.} \quad \|\hat{\xi}_{k+1}^A\|_F \le c\|\hat{B}_{k+1} - \hat{B}_k\|_F, \\
    \exists \, \hat{\xi}_{k+1}^B \in \partial_B g(\hat{A}_{k+1}, \hat{B}_{k+1}) \quad &\text{s.t.} \quad \|\hat{\xi}_{k+1}^B\|_F = 0.
\end{aligned}
\end{equation*}
\end{prop}

Together, \Cref{prop:suff_desc,prop:subgrad} imply that as the successive difference between iterates vanishes, the sequence $\{\hat{A}_k, \hat{B}_k\}$ converges to a joint stationary point $(\hat{A}, \hat{B})$ satisfying the first-order optimality conditions:
$$ 0 \in \partial_A g(\hat{A}, \hat{B}) \quad \text{and} \quad 0 \in \partial_B g(\hat{A}, \hat{B}). $$

\begin{rem}
If $(\hat{A}, \hat{B})$ is a stationary point of \eqref{eq:obj_func}, it can be shown via a contradiction argument that the solution must satisfy the balancing condition 
$ \lambda_A P_A(\hat{A}) = \lambda_B P_B(\hat{B}). $
This equality effectively handles the scale ambiguity inherent in the bilinear form and ensures the numerical identifiability of the factor matrices.
\end{rem}

While \autoref{thm:converge} establishes the global convergence of \autoref{algo:alt_opt} from an arbitrary starting point, the non-convex nature of the objective landscape implies that the specific stationary point reached depends on the initial neighborhood. In the following section, we provide a rigorous analysis of the Stage 1 initialization and its implications for the statistical accuracy of the resulting estimator.

\section{Statistical Consistency and Error Bounds}\label{sec:consistency}

The proof of consistency for the estimators $(\hat{A}, \hat{B})$ proceeds in three key steps. First, we demonstrate that the Nearest Kronecker Product (NKP) initialization provides a reliable ``warm start" by ensuring the initial estimates reside within a sufficiently small neighborhood of the true parameters $(\bar{A}, \bar{B})$. Second, we establish a contraction property for the alternating updates within this neighborhood, which yields a preliminary bound on the estimation error. Finally, we refine this bound using arguments from high-dimensional penalized estimation to show that the second-stage refinement achieves the optimal statistical rate, matching that of an oracle procedure (see \autoref{sec:oracle} and discussion therein).

As established in the previous section, the non-convexity (biconvexity) of the joint objective function necessitates restricting the optimization to a sufficiently well-behaved neighborhood of the true parameters. We now demonstrate that, under mild regularity conditions, the intermediate estimator $\widehat{C}$ from \eqref{eq:init_C} and the resulting Kronecker factors $(\hat{A}_0, \hat{B}_0)$ from \eqref{eq:init_AB} are statistically consistent with high probability. Consequently, they provide a reliable starting point for the Stage 2 refinement. 

Throughout this section, let $\bar{A}$, $\bar{B}$, and $\bar{C} = \bar{B} \otimes \bar{A}$ denote the true parameters. The following proposition establishes (i) a non-asymptotic deviation bound for the sparse initializer $\widehat{C}$ and (ii) the consistency of the factors $(\hat{A}_0, \hat{B}_0)$ recovered via the NKP algorithm, provided the system satisfies appropriate identifiability and scaling conditions.

\begin{prop}\label{prop:init_consistent}
    Suppose \Cref{ass:stationary,ass:bound_const,ass:parspace,ass:RSC} hold, and let the dual norm of $P_C$ be defined:
    \begin{equation}\label{eq:P_C_dual}
        P_C^*(C) = \sup \{ \langle V \otimes U, C \rangle : P_A(U) = 1, P_B(V) = 1 \}.
    \end{equation}
    Then, the following non-asymptotic bounds hold:
    \begin{enumerate}
        \item \textbf{Initializer:} If the regularization parameter satisfies $\lambda_C \ge 2 P_C^*(\nabla f(\bar{C}))$, then
        $$ \|\widehat{C} - \bar{C}\|_F \le \frac{2 \lambda_C \Psi_A \Psi_B}{\alpha \gamma}. $$

        \item \textbf{NKP Approximation:} If $\alpha \gamma \kappa \sqrt{pq} \succsim \lambda_C \Psi_A \Psi_B$, and the threshold parameters satisfy $c_A = O\big(\frac{\lambda_C \Psi_A \Psi_B}{\alpha \gamma \kappa_B \Psi(\mathbb{R}^{p\times p}, P_A) \sqrt{q}}\big)$ and $c_B = O\big(\frac{\lambda_C \Psi_A \Psi_B}{\alpha \gamma \kappa_A \Psi(\mathbb{R}^{q \times q}, P_B) \sqrt{p}}\big)$, then under the normalization $\|\bar{A}\|_F / \|\bar{B}\|_F = \|\hat{A}_0\|_F / \|\hat{B}_0\|_F$, there exists $c > 0$ such that:
        $$ q \kappa_B^2 \|\hat{A}_0 - \bar{A}\|_F^2 + p \kappa_A^2 \|\hat{B}_0 - \bar{B}\|_F^2 \le \frac{c \lambda_C^2 \Psi^2_A \Psi^2_B}{\alpha^2 \gamma^2}. $$
    \end{enumerate}
\end{prop}

\begin{rem}\label{rem:tensor_norm}
    The dual norm definition in \eqref{eq:P_C_dual} implies the subspace compatibility relation $\Psi(\mathcal{S}_C, P_C) = \Psi_A \Psi_B$ for the Kronecker subspace $\mathcal{S}_C = \{B \otimes A : A \in \mathcal{S}_A, B \in \mathcal{S}_B\}$. This holds naturally when $P_A$ and $P_B$ belong to the same norm family (e.g., both lasso or both nuclear norms). While the theoretical $P_C$ can be complex for combinations of penalties (e.g, group lasso for $A$, low rank for $B$), our implementation uses the $\ell_1$ norm for $P_C$. In this setting, consistency is maintained as long as $\Psi(\mathcal{S}_B \otimes \mathcal{S}_A, P_C) \asymp \Psi_A \Psi_B$, a condition satisfied under the structural assumptions of \citet{negahban2012} and \citet{bai2023}.
\end{rem}

The proof for the $\widehat{C}$ bound employs standard high-dimensional M-estimation techniques. The consistency of the NKP factors $(\hat{A}_0, \hat{B}_0)$ follows by interpreting the Kronecker product as a singular value decomposition problem in a rearranged space and applying the Davis--Kahan theorem \citep{davis1970} to bound the resulting subspace perturbation.

To establish local contraction of the alternating updates and sharpen the final error rates, we introduce a regularity condition on the Hessian of the objective $f(A, B)$ in \eqref{eq:obj_func}. 
\begin{ass}\label{ass:hessian}
    There exists a constant $\underline{\alpha} < \alpha$ such that the Hessian 
    \[
    \begin{small}
    \bar{H} = 
    \begin{pmatrix}
        \bar{H}_{AA} & \bar{H}_{AB} \\ \bar{H}_{BA} & \bar{H}_{BB}
    \end{pmatrix}
    \end{small}
    \]
    evaluated at $(\bar{A}, \bar{B})$ has positive definite Schur complements satisfying
    \[
    \bar{H}_{AA} - \bar{H}_{AB} \bar{H}_{BB}^{-1} \bar{H}_{BA} \succ \underline{\alpha} \gamma \min(\kappa_A^2 p, \kappa_B^2 q)\, I,
    \quad
    \bar{H}_{BB} - \bar{H}_{BA} \bar{H}_{AA}^{-1} \bar{H}_{AB} \succ \underline{\alpha} \gamma \min(\kappa_A^2 p, \kappa_B^2 q)\, I.
    \]
\end{ass}

\begin{rem}
    The block components of the Hessian $\bar{H}$ at $(\bar{A}, \bar{B})$ are given by:
    \[
    \begin{aligned}
    \bar{H}_{AA}  = \frac{1}{T} \sum_t X_{t-1} \bar{B}' \bar{B} X_{t-1}' \otimes I_p, 
    \qquad 
    \bar{H}_{BB} = \frac{1}{T} \sum_t X_{t-1}' \bar{A}' \bar{A} X_{t-1} \otimes I_q,\\
    \bar{H}_{AB}  = \bar{H}_{BA}' = \frac{1}{T} \sum_t \Big(X_{t-1} \otimes (X_t - \bar{A} X_{t-1} \bar{B}') - X_{t-1} \bar{B}' \otimes \bar{A} X_{t-1} \mathbf{K}_q \Big),
    \end{aligned}
    \]
    where $\mathbf{K}_q$ satisfies $\Vect(X') = \mathbf{K}_q \Vect(X)$ for $X \in \mathbb{R}^{q \times q}$. Under \Cref{ass:stationary,ass:parspace,ass:bound_const,ass:RSC}, we have $\alpha \gamma \kappa_B^2 q\, I \prec \bar{H}_{AA} \prec \gamma \kappa_B^2 q\, I$ and $\alpha \gamma \kappa_A^2 p\, I \prec \bar{H}_{BB} \prec \gamma \kappa_A^2 p\, I$. Moreover, the positive definiteness of the Schur complements implies the existence of a contraction factor
    \begin{equation}\label{eq:contraction_factor}
        \tau \coloneqq \|\bar{H}_{AA}^{-1/2} \bar{H}_{AB} \bar{H}_{BB}^{-1} \bar{H}_{BA} \bar{H}_{AA}^{-1/2}\| < 1 - \underline{\alpha} / \alpha < 1.
    \end{equation}
\end{rem}

As established in \Cref{subsec:pd_schur}, these Schur complements are positive definite with high probability under appropriate scaling of the sample size T relative to the model dimensions.

The following proposition demonstrates that, given a sufficiently accurate initialization, the alternating updates remain stable and within a contraction neighborhood of the true parameters $(\bar{A}, \bar{B})$. This stability ensures uniform bounds on the estimation error across all iterations and effectively restricts the search to a local region where the objective function is well-behaved.

\begin{prop}\label{prop:contract}
Suppose \Cref{ass:stationary,ass:parspace,ass:bound_const,ass:RSC,ass:hessian} are satisfied and the conditions of \Cref{prop:init_consistent} hold. If the regularization parameters satisfy $P_A^*(\nabla_A f(\bar{A}, \bar{B})) \le \lambda_A \precsim \kappa_B \sqrt{q} \Psi_B \lambda_C / \sqrt{\alpha}$ and $P_B^*(\nabla_B f(\bar{A}, \bar{B})) \le \lambda_B \precsim \kappa_A \sqrt{p} \Psi_A \lambda_C / \sqrt{\alpha}$, then the sequence of estimators remains bounded within a neighborhood of the true parameters $(\bar{A}, \bar{B})$. 

Specifically, let $\|X\|_{H}^2 \coloneqq \Vect(X)' H \Vect(X)$ denote the seminorm induced by a positive semidefinite matrix $H$. There exists a constant $\omega > 0$ such that for any iteration $k \ge 0$:
$$ \|\hat{A}_{k+1} - \bar{A}\|_{\bar{H}_{AA}} + \|\hat{B}_{k+1} - \bar{B}\|_{\bar{H}_{BB}} \le \frac{\omega \lambda_C \Psi_A \Psi_B}{\alpha \sqrt{\gamma}}. $$
Further, if the signal-to-noise ratio satisfies $\alpha^2 \gamma^2 \min(p, q) \succsim \lambda_C^2 \Psi_A^2 \Psi_B^2$, the final Frobenius error scales as:
$$ \|\hat{A} - \bar{A}\|_F^2 \le \frac{\omega^2 \lambda_C^2 \Psi_A^2 \Psi_B^2}{\alpha^3 \gamma^2 \kappa_B^2 q}, \qquad \|\hat{B} - \bar{B}\|_F^2 \le \frac{\omega^2 \lambda_C^2 \Psi_A^2 \Psi_B^2}{\alpha^3 \gamma^2 \kappa_A^2 p}. $$
\end{prop}

The following theorem unifies these local contraction results and initialization bounds to provide high-probability consistency rates for the estimators $(\hat{A}, \hat{B})$, explicitly characterizing the error in terms of the penalty levels, problem dimensions, and the geometric complexity of the parameter space.

\begin{thm}\label{thm:unified_consist}
    Suppose the conditions of \Cref{prop:contract} hold. Let $P_C^*$ be the dual norm defined in \eqref{eq:P_C_dual}, and define the aggregate deviation term:
    $$ \mathfrak{p}_C = P_C^*(\hat{\Xi}) + P_C^*((I_q \otimes \bar{A}) (\hat{\Gamma} - \Gamma) (\bar{B}' \otimes I_p)) + P_C^*((I_q \otimes \bar{A}) \Gamma (\bar{B}' \otimes I_p)). $$
    If the regularization parameters $(\lambda_A, \lambda_B)$ satisfy the lower bounds
    \begin{equation*}
    \begin{aligned}
        \lambda_A &\ge P_A^*(\nabla_A f(\bar{A}, \bar{B})) + \frac{\omega^2 q}{2 \alpha \kappa_A^2 p} \sup_{\|u\|=\|v\|=1} P_A^*((u' \otimes \bar{A}) \hat{\Gamma} (v \otimes I_p)) + \sqrt{\frac{\omega^2 q}{2 \alpha \kappa_A^2 p}} \Psi_B \mathfrak{p}_C, \\
        \lambda_B &\ge P_B^*(\nabla_B f(\bar{A}, \bar{B})) + \frac{\omega^2 p}{2 \alpha \kappa_B^2 q} \sup_{\|u\|=\|v\|=1} P_B^*((I_q \otimes u') \hat{\Gamma} (\bar{B}' \otimes v)) + \sqrt{\frac{\omega^2 p}{2 \alpha \kappa_B^2 q}} \Psi_A \mathfrak{p}_C,
    \end{aligned}
    \end{equation*}
    then the joint estimation error satisfies:
    \begin{equation}\label{eq:est_error}
        \kappa_B^2 q \|\hat{A} - \bar{A}\|_F^2 + \kappa_A^2 p \|\hat{B} - \bar{B}\|_F^2 \le \frac{4 \lambda_A^2 \Psi_A^2}{\alpha^2 \gamma^2 \kappa_B^2 q} + \frac{4 \lambda_B^2 \Psi_B^2}{\alpha^2 \gamma^2 \kappa_A^2 p}.
    \end{equation}
\end{thm}

\begin{rem}
    When the problem is dimensionally unbalanced—for instance, if $p$ is fixed while $q \to \infty$—consistency can be established with significantly weaker regularization on the finite-dimensional factor $A$. In such cases, a smaller penalty $\lambda_A$ is sufficient to preserve the error rate in \eqref{eq:est_error}. We provide a detailed treatment of these unbalanced regimes in \autoref{subsec:unbal} of the Supplementary Material.
\end{rem}

To derive explicit high-probability rates for specific structural penalties, we must control the stochastic deviations of the sample covariance and noise terms. We leverage concentration inequalities for stable VAR processes; for key results, we refer the reader to \citet[Proposition 2.4]{basu2015}.

We begin by defining the characteristic constant $\phi$, which captures the spectral properties of the VAR process and the Kronecker-structured transition matrix:
\begin{equation}\label{eq:phi}
\phi \coloneqq \min \left\{ \phi > 0 : 
\begin{aligned}
    \phi &\ge \Lambda_{\max}(\Sigma_q \otimes \Sigma_p) \left(1 + \frac{1 + \mu_{\max}(\mathcal{A})}{\mu_{\min}(\mathcal{A})}\right) \\
    \phi \kappa_B &\ge \Lambda_{\max}(\Sigma_q \otimes \Sigma_p) \left( \kappa_B^2 + \frac{\kappa_B + \mu_{\max}(\mathcal{A})}{\mu_{\min}(\mathcal{A})} \right) \\
    \phi \kappa_A &\ge \Lambda_{\max}(\Sigma_q \otimes \Sigma_p) \left( \kappa_A^2 + \frac{\kappa_A + \mu_{\max}(\mathcal{A})}{\mu_{\min}(\mathcal{A})} \right)
\end{aligned} 
\right\},
\end{equation}
where $\mathcal{A}(z) = I - (B \otimes A) z$ is the characteristic polynomial of the vectorized process $\Vect(X_t)$. The associated spectral quantities are defined as:
\[
\mu_{\max}(\mathcal{A}) = \max_{|z|=1} \Lambda_{\max}(\mathcal{A}^*(z) \mathcal{A}(z)), \qquad \mu_{\min}(\mathcal{A}) = \min_{|z|=1} \Lambda_{\min}(\mathcal{A}^*(z) \mathcal{A}(z)).
\]

The following proposition establishes non-asymptotic deviation inequalities for the key empirical process terms. These bounds, stated in both entrywise and operator norms, provide the theoretical basis for our high-probability selection of the penalty parameters.

\begin{prop}\label{prop:dev_bound}
Let $\phi$ be as defined in \eqref{eq:phi}. Suppose \Cref{ass:stationary,ass:parspace} are satisfied. For any $B \in \mathcal{S}_B$ and $A \in \mathcal{S}_A$, the following deviation inequalities hold for any $\zeta > 0$:
\begin{equation*}
\begin{aligned}
    \mathbb{P}\left( u' \left(\frac{1}{T}\sum_{t=1}^T X_{t-1} B' E_t'\right) u > c_0 \phi \kappa_B q \zeta \right)  &\le c_1 \exp\left(-c_2 T q \min(\zeta^2, \zeta)\right), \\
    \mathbb{P}\left( v' \left(\frac{1}{T}\sum_{t=1}^T X_{t-1}' A' E_t \right) v > c_0 \phi \kappa_A p \zeta \right)  &\le c_1 \exp\left(-c_2 T p \min(\zeta^2, \zeta)\right).
\end{aligned}
\end{equation*}
In particular, if the sample size satisfies $T q \succsim \log(pq)$ and $T p \succsim \log(pq)$, then the entrywise $\ell_\infty$-bounds hold with high probability:
\begin{equation}\label{eq:dev_bnds_inf}
\begin{aligned}
    \mathbb{P}\left( \left\| \frac{1}{T}\sum_{t=1}^T X_{t-1} B' E_t' \right\|_{\infty} > c_0 \phi \kappa_B \sqrt{\frac{q \log(pq)}{T}} \right) &\le c_1 (pq)^{-c_2}, \\
    \mathbb{P}\left( \left\| \frac{1}{T}\sum_{t=1}^T X_{t-1}' A' E_t \right\|_{\infty} > c_0 \phi \kappa_A \sqrt{\frac{p \log(pq)}{T}} \right) &\le c_1 (pq)^{-c_2}.
\end{aligned}
\end{equation}
Furthermore, if $T q \succsim p$ and $T p \succsim q$, the spectral norm deviations satisfy:
\begin{equation}\label{eq:dev_bnds_spec}
\begin{aligned}
    \mathbb{P}\left( \left\| \frac{1}{T}\sum_{t=1}^T X_{t-1} B' E_t' \right\| > c_0 \phi \kappa_B \sqrt{\frac{pq}{T}} \right) &\le c_1 (pq)^{-c_2}, \\
    \mathbb{P}\left( \left\| \frac{1}{T}\sum_{t=1}^T X_{t-1}' A' E_t \right\| > c_0 \phi \kappa_A \sqrt{\frac{pq}{T}} \right) &\le c_1 (pq)^{-c_2}.
\end{aligned}
\end{equation}
\end{prop}

\subsection{Sparse \& Group-Sparse Setting}
\label{sec:sparse-MAR}

To obtain optimal high-dimensional convergence rates for
$(\widehat{A},\widehat{B})$ under (group) sparsity, we must account for the bilinear interaction inherent in the MAR regularized objective function. Unlike the VAR case, the population expansion of the MAR objective function around the true parameters $(\bar{A},\bar{B})$ produces cross terms like 
$\langle \Delta_A X_{t-1} \bar{B}',\, \bar{A} X_{t-1}\Delta_B' \rangle$, where $\Delta_A= \widehat{A} - \bar{A}$ and $\Delta_B= \widehat{B} - \bar{B}$. These terms must be dominated by the leading quadratic forms. Bounding these interactions requires controlling $P_C^*(M(\bar{A},\bar{B}))$, where $M(A,B):=(I\otimes A)\Gamma(B'\otimes I)$. We define the following incoherence measure:
\[
\operatorname{Incoh}(\bar{A},\bar{B}) := \frac{P_C^*(M(\bar{A},\bar{B}))}{\|\bar{A}\| \|\Gamma\| \|\bar{B}\|}.
\]
For lasso and group lasso penalties, $P_C^*(M)=\|M\|_\infty$. The following assumption enforces coordinate-wise \textit{delocalization}, ensuring the mass of $M$ is not concentrated in a few entries.
\begin{ass}[Incoherence]\label{ass:inco}
There exists $\eta>0 \text{ such that } \operatorname{Incoh}(\bar{A},\bar{B}) \le \eta (pq)^{-1/2}.$
\end{ass}
Geometrically, Assumption~\ref{ass:inco} ensures that the bilinear interaction remains subordinate to the curvature terms, where the scale $(pq)^{-1/2}$ corresponds to a near-uniform distribution of mass across the canonical basis. In contrast, for low-rank penalties (see \autoref{cor:low_rank}), $P_C^*(M)$
reduces to an operator-type norm that is naturally controlled by the global curvature and \autoref{ass:parspace}, rendering an explicit incoherence assumption unnecessary.

The following corollary specializes \Cref{thm:unified_consist} to (group) Lasso penalties using the deviation bounds from \Cref{prop:dev_bound}.

\begin{cor}\label{cor:sparse}
    Suppose \Cref{ass:inco} is satisfied, and the conditions of \Cref{thm:unified_consist} hold. If $P_A$ and $P_B$ are from the (group) lasso family and $T \succsim \log(pq)$, then there exist constants $c_1, c_2 > 0$ such that, with probability at least $1 - c_1 \exp(-c_2 \log(pq))$,
    \begin{equation}\label{eq:rate_sparse}
    \begin{aligned}
         \kappa_B^2 q \|\bar{A} - \hat{A}\|_F^2 + \kappa_A^2 p \|\bar{B} - \hat{B}\|_F^2 \precsim \underbrace{\frac{\phi^2 \Psi_A^2 \log(pq) + \phi^2 \Psi_B^2 \log(pq)}{\alpha^2 \gamma^2 T}}_{\text{Estimation Error}}\\
         \qquad + \underbrace{\frac{\Psi_A^2 q}{\alpha^4 p^2} + \frac{\Psi_B^2 p}{\alpha^4 q^2} + \frac{p+q}{pq} \left(\frac{\phi^2 \Psi_A^2 \Psi_B^2 \log(pq)}{\alpha^3 \gamma^2 T} + \frac{\eta^2 \Psi_A^2 \Psi_B^2}{\alpha^3 p q} \right)}_{\text{Optimization Error}},
    \end{aligned}
    \end{equation}
    where $\Psi_X = \sqrt{s_X}$ when $X$ is from an $s_X$-sparse space and $\Psi_X = \sqrt{m_X g_X}$ when $X$ is group sparse with $g_X$ nonzero groups and maximal group size $m_X$, for $X \in \{A,B\}$.
\end{cor}

\begin{rem}
    The bound in \eqref{eq:rate_sparse} is obtained by substituting the high-probability bounds for $\lambda_A$ and $\lambda_B$ into \eqref{eq:est_error} and some algebraic manipulation. The right-hand side of \eqref{eq:rate_sparse} decomposes into a statistical estimation error and an optimization error. The former matches the oracle result established in \Cref{lem:sparse_oracle}, and reflects the ``array replication" effect, whereby the cross-sectional dimension also contributes to statistical consistency. Conversely, the optimization error originates from the inherent nonidentifiability of the model formulation and does not vanish as the sample size $T$ increases. In this context, the incoherence condition in \Cref{ass:inco} is crucial for refining this term, ensuring it scales appropriately with sparsity; for instance, through ratios such as $\frac{s_A}{p^2}$ or $\frac{s_B}{q^2}$, which remain small under correctly specified high-dimensional models.
\end{rem}

\subsection{Low Rank Setting}
\label{sec:low-rank-MAR}

We now consider nuclear-norm penalties. In this regime, the relevant dual norms are operator-type quantities controlled by the spectral properties of the process.

\begin{cor}\label{cor:low_rank}
    Suppose the conditions of \Cref{thm:unified_consist} hold. If $P_A$ and $P_B$ correspond to nuclear norms and $T \succsim p + q$, then there exist constants $c_1, c_2 > 0$ such that, with probability at least $1 - c_1 \exp(- c_2 \log(pq))$,
    \begin{equation}\label{eq:rate_lowrank}
    \begin{aligned}
         \kappa_B^2 q \|\bar{A} - \hat{A}\|_F^2 + \kappa_A^2 p \|\bar{B} - \hat{B}\|_F^2 \precsim \underbrace{\frac{\phi^2 \Psi_A^2 p + \phi^2 \Psi_B^2 q}{\alpha^2 \gamma^2 T}}_{\text{Estimation Error}}\\
         \qquad + \underbrace{\frac{\Psi_A^2 q}{\alpha^4 p^2} + \frac{\Psi_B^2 p}{\alpha^4 q^2} + \frac{p+q}{pq} \left(\frac{\phi^2 \Psi_A^2 \Psi_B^2 (p + q)}{\alpha^3 \gamma^2 T} + \frac{\Psi_A^2 \Psi_B^2}{\alpha^3} \right)}_{\text{Optimization Error}},
    \end{aligned}
    \end{equation}
    where $\Psi_A = \sqrt{r_A}$ and $\Psi_B = \sqrt{r_B}$ are the rank constraints.
\end{cor}

\begin{rem}
    Similarly, the right-hand side of \eqref{eq:rate_lowrank} decomposes into a statistical estimation error, which matches the oracle result in \Cref{lem:low_rank_oracle}, and an optimization error. A significant component of the latter is at most of order $\frac{r_A}{p}$ or $\frac{r_B}{q}$, ensuring that the optimization error becomes small when the underlying model is truly low-rank.
\end{rem}

\subsection{Mixed Structural Constraints}

Finally, we address the setting where $A$ and $B$ satisfy different structural constraints, such as a sparse $A$ and a low-rank $B$.

\begin{cor}\label{cor:mixed}
    Suppose \Cref{ass:inco} holds, and the conditions of \Cref{thm:unified_consist} are satsifed. If $P_A$ is the (group) lasso penalty, $P_B$ is the nuclear norm one, and $T \succsim \log(pq) + q$, then there exist constants $c_1, c_2 > 0$ such that, with probability at least $1 - c_1 \exp(-c_2 \log(pq))$,
    \begin{equation}\label{eq:rate_mixed}
    \begin{aligned}
         \kappa_B^2 q \|\bar{A} - \hat{A}\|_F^2 + \kappa_A^2 p \|\bar{B} - \hat{B}\|_F^2 \precsim \underbrace{\frac{\phi^2 \Psi_A^2 \log(pq) + \phi^2 \Psi_B^2 q}{\alpha^2 \gamma^2 T}}_{\text{Estimation Error}}\\
         \qquad + \underbrace{\frac{\Psi_A^2 q}{\alpha^4 p^2} + \frac{\Psi_B^2 p}{\alpha^4 q^2} + \frac{p+q}{pq} \left(\frac{\phi^2 \Psi_A^2 \Psi_B^2 (\log(pq) + q)}{\alpha^3 \gamma^2 T} + \frac{\eta^2 \Psi_A^2 \Psi_B^2 q}{\alpha^3 p} \right)}_{\text{Optimization Error}},
    \end{aligned}
    \end{equation}
    where $\Psi_A = \sqrt{s_A}$ (sparse) or $\sqrt{m_A g_A}$ (group sparse), and $\Psi_B = \sqrt{r_B}$.
\end{cor}

\begin{rem}
    The last term $\frac{p+q}{pq} \times \frac{\eta^2 \Psi_A^2 \Psi_B^2 q}{p}$ reflects the benefit of the incoherence condition. Without such an assumption, this term would generally revert to a larger bound of the form $\frac{p+q}{pq} \times \Psi_A^2 \Psi_B^2$.
\end{rem}

\section{Oracle Estimation Rates of $A$ and $B$}
\label{sec:oracle}

To conclude the theoretical analysis, we provide the oracle estimation rates, which represent the fundamental statistical limits of the MAR(1) model. These rates reflect the error of an \textit{ideal} estimator that can perfectly navigate the non-convex objective, effectively isolating the ``statistical price" of the model's structural complexity from the ``optimization price" of the alternating algorithm.

The joint error bounds established in \Cref{cor:sparse,cor:low_rank,cor:mixed} consist of two distinct parts: a \emph{statistical} component, which aligns with the oracle rates for the assumed structural constraints, and an \emph{optimization} component, which accounts for the residual error of the non-convex alternating procedure. To characterize the intrinsic statistical difficulty of the MAR estimation problem independently of algorithmic artifacts, we establish \emph{oracle} results. These results demonstrate that, under the same structural assumptions, there exist estimators (potentially local minimizers) that achieve optimal statistical rates.

In the statistical literature, non-convexity typically arises from either the penalty function \citep{Fan01122001} or the loss function itself \citep{Leng01092012, chen2021, sun2025}. A common theoretical benchmark in such settings is to establish \emph{separate oracle consistency}. For the structured, regularized MAR problem, this corresponds to proving the existence of estimators for $A$ and $B$ that attain the corresponding oracle rates. Such results characterize the intrinsic statistical difficulty of the problem and are independent of any specific algorithm. However, in non-convex settings, the existence of an oracle estimator does not guarantee algorithmic recoverability: optimization procedures may be sensitive to initialization and can converge to local stationary points rather than the global optimum. This complication is absent in convex problems (e.g., classical vector autoregression \citep{basu2015}), where the objective admits a unique global minimizer and standard algorithms converge irrespective of initialization.

\noindent Despite this limitation, oracle bounds remain a vital theoretical baseline, as they demonstrate the attainability of optimal statistical rates in principle. From a practical standpoint, the algorithmic guarantees derived in \Cref{cor:sparse,cor:low_rank,cor:mixed} are the essential counterparts for reliable inference. In the following, we provide the explicit oracle rates for the sparse, low-rank, and mixed settings to complete our theoretical characterization.

\subsection{Oracle rates in the sparse \& group sparse setting}

\begin{lem}\label{lem:sparse_oracle}
Suppose \Cref{ass:stationary,ass:bound_const,ass:parspace,ass:RSC,ass:inco} hold. If $P_A$ and $P_B$ are (group) lasso norms, $T \succsim \log(pq)$, and 
$T \alpha^2 \gamma^2 \min(p,q) \gg \Psi_A^2 \Psi_B^2 \phi^2 \log(pq)$,
then there exist estimators $\hat{\hat{A}}$ and $\hat{\hat{B}}$ such that
\[
\|\hat{\hat{A}}-\bar{A}\|_F^2 = O_p\!\left( \frac{\phi^2 \Psi_A^2 \log(pq)}{\alpha^2 \gamma^2\, q T\, \kappa_B^2}\right),
\qquad
\|\hat{\hat{B}}-\bar{B}\|_F^2 = O_p\!\left( \frac{\phi^2 \Psi_B^2 \log(pq)}{\alpha^2 \gamma^2\, p T\, \kappa_A^2}\right).
\]
\end{lem}

These rates are consistent with \cite[Proposition~3.3]{basu2015} when one dimension is fixed, revealing a natural ``array replication" effect: even in settings with a small temporal dimension $T$, a sufficiently large cross-sectional dimension $p$ or $q$ provides enough structured information to yield non-trivial statistical consistency.

\subsection{Oracle rates in the low rank setting}

\begin{lem}\label{lem:low_rank_oracle}
Suppose \Cref{ass:stationary,ass:bound_const,ass:parspace,ass:RSC} hold. If $P_A$ and $P_B$ are nuclear norms, $T \succsim p+q$, and 
$T \alpha^2 \gamma^2 \min(p,q) \gg \Psi_A^2 \Psi_B^2 \phi^2 (p+q)$,
then there exist estimators $\hat{\hat{A}}$ and $\hat{\hat{B}}$ such that
\[
\|\hat{\hat{A}}-\bar{A}\|_F^2 
= O_p\!\left( \frac{p\,\phi^2 \Psi_A^2}{\alpha^2 \gamma^2\, q T\, \kappa_B^2}\right),
\qquad
\|\hat{\hat{B}}-\bar{B}\|_F^2 
= O_p\!\left( \frac{q\,\phi^2 \Psi_B^2}{\alpha^2 \gamma^2\, p T\, \kappa_A^2}\right),
\]
where $\Psi_A=\sqrt{r_A}$ and $\Psi_B=\sqrt{r_B}$.
\end{lem}

\begin{rem}
Similar to the sparse case, the low-rank oracle rates benefit from the Kronecker structure. The effective parameter count for $A$ is $r_A p$, rather than $p^2$, and the ``sample size" is effectively augmented by the dimension of the complementary coefficient matrix (e.g., $B$). Also, as previously noted, an incoherence condition like \Cref{ass:inco} is not required.
\end{rem}

\subsection{Oracle rates in the mixed constraints setting}

\begin{ass}[Incoherence condition for mixed constraints]\label{ass:inco_mixed}
There exists $\eta > 0$ such that 
\[
\operatorname{Incoh}(\bar{A},\bar{B}) \le \eta/\sqrt{\max(p,q)}.
\]
\end{ass}
\noindent Intuitively, in the mixed regime where $\bar{A}$ is sparse and $\bar{B}$ is low-rank, the dual norm $P_C^*(M(\bar{A},\bar{B}))$ captures a \emph{blockwise spectral} alignment rather than a purely entry-wise one. Assumption~\ref{ass:inco_mixed} rules out ``rank-one-like" coherence at the block level and is notably weaker than the $(pq)^{-1/2}$ scaling required in the fully sparse regime (see  \autoref{ass:inco}). 

We emphasize that this explicit condition was not required for the algorithmic guarantee in \autoref{cor:mixed}, as the interaction term was absorbed into the (potentially sub-optimal) optimization error bound. In the current oracle analysis, however, we aim to establish the tightest possible statistical rates, which necessitates controlling this bilinear interaction at the appropriate statistical scale. With \autoref{ass:inco_mixed} established, we now present the oracle rates for the mixed-constraint setting.

\begin{lem}\label{lem:mixed_oracle}
Suppose \Cref{ass:stationary,ass:bound_const,ass:parspace,ass:RSC,ass:inco_mixed} hold. If $P_A$ is (group) Lasso and $P_B$ is nuclear norm, $T \succsim q+\log(pq)$, and 
$T \alpha^2 \gamma^2 \min(p,q) \gg \Psi_A^2 \Psi_B^2 \phi^2 (q+\log(pq))$,
then there exist estimators $\hat{\hat{A}}$ and $\hat{\hat{B}}$ such that
\[
\|\hat{\hat{A}}-\bar{A}\|_F^2 
= O_p\!\left( \frac{\phi^2 \Psi_A^2 \log(pq)}{\alpha^2 \gamma^2\, q T\, \kappa_B^2}\right),
\qquad
\|\hat{\hat{B}}-\bar{B}\|_F^2 
= O_p\!\left( \frac{\phi^2 q\,\Psi_B^2 }{\alpha^2 \gamma^2\, p T\, \kappa_A^2}\right),
\]
where $\Psi_A=\sqrt{s_A}$ (or $\sqrt{m_A g_A}$ for group sparse) and $\Psi_B=\sqrt{r_B}$.
\end{lem}

\noindent
\begin{rem}{(Technical road map and theoretical challenges.)}
The high-level proof strategy for \Cref{lem:sparse_oracle,lem:low_rank_oracle,lem:mixed_oracle} follows a local-oracle framework for nonconvex estimation problems (\cite{Fan01122001,Leng01092012}). We analyze structured perturbations of the parameters around the target solution and restrict attention to a neighborhood whose radius is calibrated to the anticipated statistical error scale under the assumed sparsity, group-sparsity or low rankness. The core task step is to show that, with high probability, the objective function is strictly larger on the neighborhood's boundary than at the target. This is achieved by uniformly lower-bounding the objective increase across all admissible perturbations, ensuring the population loss's deterministic curvature dominates finite-sample stochastic noise. The neighborhood radius and associated constants are chosen to ensure that this domination holds uniformly over the structured parameter class.

\noindent Although the overall proof strategy is inspired by this general framework, the technical execution is fundamentally distinct. In particular, our objective function exhibits structural and probabilistic complexities arising from temporal dependence, which are absent in prior works that primarily focus on independent observations. These features require novel arguments to control stochastic fluctuations and establish uniform curvature properties in a time-dependent, matrix-valued setting. Consequently, the analysis departs substantially from traditional oracle proofs, despite sharing a common conceptual framework.
\end{rem}

\section{Performance Evaluation}\label{sec:simu}

The performance of the proposed two-stage estimation algorithm is assessed through experiments on synthetic data, aiming to  quantify the performance gains achieved by the alternating least-squares refinement step relative to the initial estimates, thereby empirically validating the error analysis established in \Cref{cor:sparse,cor:low_rank,cor:mixed}. To assess the robustness of the framework, we examine estimation sensitivity across varying temporal dimensions $T$ and different spectral radii $\rho(B \otimes A)$ of the transition matrix. 
%These experiments demonstrate how the interplay between sample size and system stability influences the contraction of the estimation error toward the oracle rates.

% We consider two representative settings. The first setting features a relatively balanced structure between the dimensions of $A$ and $B$, with $(p,q) = (64, 48)$, and comparable sparsity levels. The second setup reflects a more heterogeneous, rectangular-shaped matrix-variate time series, with $(p,q) = (24, 128)$.

The analysis focuses on two representative settings: (i)
\textit{Sparse and Group-Sparse:} $A$ is group-sparse and $B$ is sparse, with $s_A$ and $s_B$ non-zero entries, respectively; (ii)
\textit{Mixed Constraints:} $A$ is group-sparse with $s_A$ non-zero entries, and $B$ is low-rank with rank $r_B$.
The group structure for $A$ is constructed by randomly assigning group labels to its entries.

For each configuration, we vary the joint spectral radius $\rho = \rho(A)\rho(B) \in \{0.5, 0.9\}$ to assess the two-stage algorithm under different levels of temporal dependence. We generate a synthetic time series of length $T_{max} = 1024$ and evaluate \autoref{algo:alt_opt} for $T \in \{64, 128, 256, 512, 1024\}$. The following metrics are used for evaluation purposes: (i) for sparse and group-sparse factors, we report the \emph{Precision}, \emph{Recall}, and \emph{F1-score} to measure the accuracy of support recovery; (ii) we quantify the estimation error using the \emph{Relative Frobenius Norm Error} (RFNE), defined as $\|\hat{M}-M\|_F/\|M\|_F$ for $M\in \{A,B\}$; (iii) we assess the model's predictive performance through the \emph{Mean Squared Forecast Error} (MSFE) over an $h$-step-ahead prediction horizon.

For setting 1, in addition to \textit{refining} the NKP solutions from \eqref{eq:init_C} and \eqref{eq:init_AB}, we also experimented with some other initialization options. For instance, (i) $A_0 = I_p$ and $B_0 = I_q$ (\textit{Identity}), and (ii) $(A_0, B_0)$ that satisfy $A_0' A_0 \bar{A}' \bar{A} = 0$ and $B_0' B_0 \bar{B}' \bar{B} = 0$ (\textit{Adversarial}).

Further, in setting 1, the dimension of the coefficient matrices $(A, B)$ are set to $(p, q) = (64, 48)$ and the percentage of nonzero entries to $(s_A / p^2, s_B / q^2) = (0.2, 0.2)$. The F1 scores in \autoref{tab:f1_scores} underscore that the initialization steps in \eqref{eq:init_C} and \eqref{eq:init_AB} are crucial for accurate support recovery. This importance is amplified in the high-dimensional regime, where the sample size $T$ is small relative to the dimensions $p$ and $q$.

\begin{table}[htbp]
    \resizebox{\textwidth}{!}{%
\begin{tabular}{@{}cccccccc@{}}
 \toprule &  & \multicolumn{3}{c}{F1 of group sparse $A \in \mathbb{R}^{64 \times 64}$} & \multicolumn{3}{c}{F1 of sparse $B \in \mathbb{R}^{48 \times 48}$} \\ \cmidrule(lr){3-5} \cmidrule(lr){6-8}
$\rho$ & $T$ & Refine & Identity & Adversarial & Refine & Identity & Adversarial \\ \midrule
\multirow{4}{*}{$0.5$} & 64 & 0.850 (0.366) & 0.000 (0.000) & 0.000 (0.000) & 0.732 (0.316) & 0.000 (0.000) & 0.000 (0.000) \\
 & 128 & 1.000 (0.000) & 0.337 (0.027) & 0.340 (0.028) & 0.907 (0.004) & 0.584 (0.119) & 0.595 (0.123) \\
 & 256 & 1.000 (0.001) & 0.591 (0.308) & 0.651 (0.324) & 0.932 (0.004) & 0.790 (0.108) & 0.799 (0.134) \\
 & 512 & 1.000 (0.000) & 1.000 (0.000) & 0.968 (0.145) & 0.949 (0.004) & 0.949 (0.004) & 0.938 (0.049) \\ \midrule
\multirow{4}{*}{$0.9$} & 64 & 0.997 (0.005) & 0.946 (0.156) & 0.997 (0.005) & 0.878 (0.011) & 0.865 (0.041) & 0.878 (0.011) \\
 & 128 & 0.999 (0.003) & 0.999 (0.003) & 0.999 (0.003) & 0.895 (0.006) & 0.895 (0.006) & 0.895 (0.006) \\
 & 256 & 1.000 (0.001) & 1.000 (0.001) & 1.000 (0.001) & 0.908 (0.006) & 0.908 (0.006) & 0.908 (0.006) \\
 & 512 & 1.000 (0.002) & 1.000 (0.002) & 1.000 (0.002) & 0.914 (0.005) & 0.914 (0.005) & 0.914 (0.005) \\
\bottomrule
\end{tabular}%
}
    \caption{F1 score for support recovery given different initializations under setting 1.}
    \label{tab:f1_scores}
\end{table}

Under the same experiment setting, \autoref{tab:init_pred} shows that \autoref{algo:alt_opt} may exhibit a slight degradation in predictive performance, less than 1\% in higher root mean squared error (RMSE) and continuous ranked probability score (CRPS), for moderate $T$. This reflects a trade-off between enhanced support recovery and overall prediction accuracy in the high-dimensional regime.

\begin{table}[htb]
    \centering
    \resizebox{\textwidth}{!}{%
\begin{tabular}{@{}cccccccc@{}}
 \toprule &  & \multicolumn{3}{c}{Prediction RMSE} & \multicolumn{3}{c}{Prediction CRPS} \\ \cmidrule(lr){3-5} \cmidrule(lr){6-8}
$\rho$ & $T$ & Refine & Identity & Adversarial & Refine & Identity & Adversarial \\ \midrule
\multirow{4}{*}{$0.5$} & 64 & 1.034 (0.046) & 1.139 (0.003) & 1.139 (0.003) & 92.488 (8.204) & 111.080 (0.498) & 111.080 (0.498) \\
 & 128 & 1.007 (0.002) & 1.004 (0.002) & 1.004 (0.002) & 53.001 (0.146) & 52.465 (0.168) & 52.484 (0.178) \\
 & 256 & 1.003 (0.003) & 1.002 (0.003) & 1.002 (0.003) & 41.573 (0.092) & 41.516 (0.100) & 41.513 (0.088) \\
 & 512 & 1.002 (0.004) & 1.002 (0.004) & 1.002 (0.004) & 39.633 (0.141) & 39.634 (0.141) & 39.631 (0.140) \\ \midrule
\multirow{4}{*}{$0.9$} & 64 & 1.028 (0.004) & 1.026 (0.006) & 1.028 (0.004) & 91.239 (0.626) & 90.923 (1.157) & 91.238 (0.628) \\
 & 128 & 1.014 (0.003) & 1.014 (0.003) & 1.014 (0.003) & 53.589 (0.171) & 53.551 (0.209) & 53.549 (0.208) \\
 & 256 & 1.007 (0.003) & 1.007 (0.003) & 1.007 (0.003) & 41.767 (0.091) & 41.766 (0.089) & 41.764 (0.089) \\
 & 512 & 1.004 (0.003) & 1.004 (0.003) & 1.004 (0.003) & 39.696 (0.111) & 39.696 (0.110) & 39.698 (0.115) \\
\bottomrule
\end{tabular}%
}
    \caption{Prediction performance given different initializations under setting 1}
    \label{tab:init_pred}
\end{table}

Further, based on the results in \autoref{sec:consistency}, specifically \Cref{cor:sparse,cor:mixed}, we define the following \textit{weighted estimation error}
\begin{equation}\label{eq:weighted_err}
    R \coloneqq p \|A - \hat{A}\|_F^2 + q \|B - \hat{B}\|_F^2,
\end{equation}
and the effective time series length
\[
T_e = \begin{cases}
    [(s_A + s_B) \log(pq)]^{-1} T, & \text{setting 1},\\
    [s_A \log(pq) + r_B q]^{-1} T, & \text{setting 2}.
\end{cases}
\]
For a  group sparse $A$, we slightly abuse notation by approximating its subspace compatibility constant as $\Psi_A^2 = s_A$. In particular, in inequalities \eqref{eq:rate_sparse} and \eqref{eq:rate_mixed}, the left-hand sides are proportional to the weighted error $R$ defined in \eqref{eq:weighted_err} when $\kappa_A = \kappa_B$. Under this configuration, the corresponding estimation error terms satisfy, e.g., for setting 1:
\[
\begin{aligned}
    \frac{\phi^2 \Psi_A^2 \log(pq) + \phi^2 \Psi_B^2 \log(pq)}{\alpha^2 \gamma^2 T} \varpropto \frac{(\Psi_A^2 + \Psi_B^2) \log(pq)}{T} \approx \frac{1}{T_e}.
\end{aligned}
\]
Consequently, ignoring optimization error terms and taking the logarithm of both sides in \eqref{eq:rate_sparse} and \eqref{eq:rate_mixed} yields:
\begin{equation}\label{eq:log_relation}
    \log(R) \le - \log(T_e) + C,
\end{equation}
where $C$ is a constant. This implies a predicted negative linear relationship between $\log(R)$ and $\log(T_e)$. We provide empirical evidence for this relationship in \Cref{fig:RvsT_gsp_sp,fig:RvsT_gsp_lr} below.

For numerical comparisons, we focus on two settings, where $A \in \mathbb{R}^{p \times p}$ is a group sparse matrix with $p = 64$, while varying the sparsity/low-rank levels and the dimension $q$ of matrix $B$.
% According to \Cref{cor:sparse,cor:mixed}, the quantity $R$ reflects both estimation error and optimization error in practice. 
As illustrated in \Cref{fig:RvsT_gsp_sp,fig:RvsT_gsp_lr}, the estimation error dominates the quantity $R$. In both cases, we observe an approximately linear relationship between $\log(R)$ and $\log(T_e)$, matching the prediction in \eqref{eq:log_relation}. This empirical behavior aligns with the theoretical analysis presented in \Cref{sec:consistency,sec:oracle}.

\begin{figure}[htb]
    \centering
    \resizebox{4in}{2.8in}{
    \includegraphics{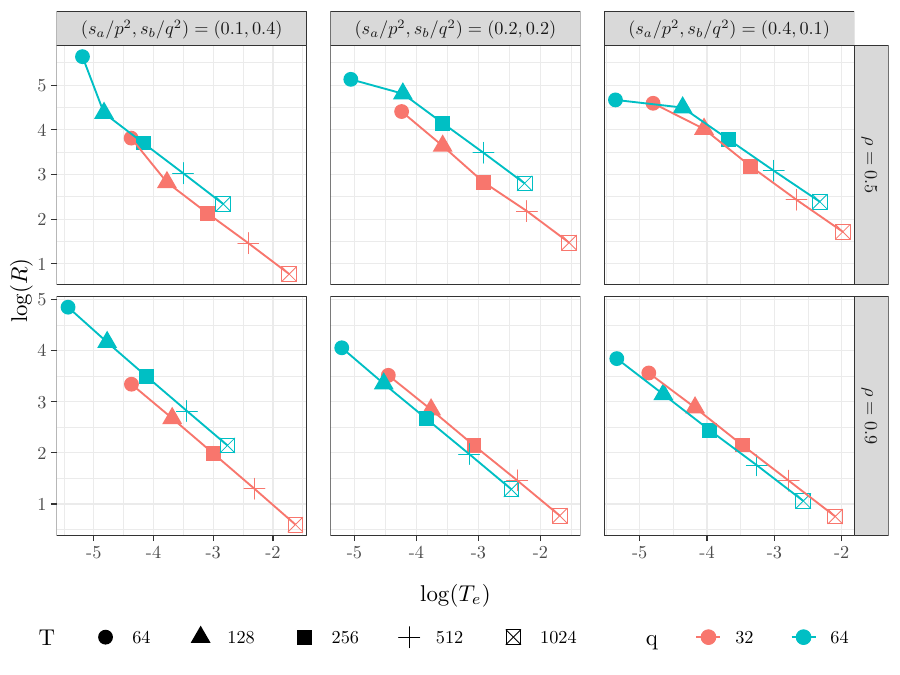}}
    \caption{Relation between $\log(R) \sim \log(T_e)$ (Setting 1).}
    \label{fig:RvsT_gsp_sp}
\end{figure}

\begin{figure}[htb]
    \centering
    \resizebox{4in}{2.8in}{
    \includegraphics{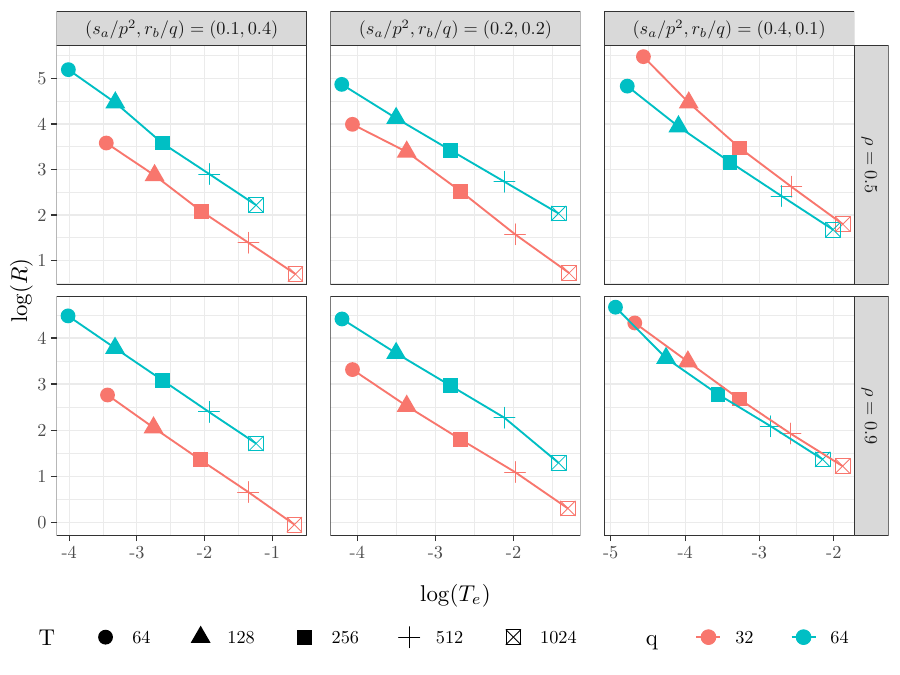}}
    \caption{Relation between $\log(R) \sim \log(T_e)$ (Setting 2).}
    \label{fig:RvsT_gsp_lr}
\end{figure}

\section{Application to Eurozone Macroeconomic Indicators}\label{sec:app}

The framework is applied to a macroeconomic time series data set spanning 11 European countries (matrix $A$ with dimension $p = 11$) from 2001 to 2019. We consider 10 monthly indicators and 5 quarterly indicators, reorganized following \cite{chakraborty2025bayesian} such that each monthly indicator corresponds to three variables, resulting in $q=35$.
 We evaluate one-step-ahead predictive performance on a held-out sample of the final 10 observations. {\color{black}For comparison, we fit ridge-penalized individual VAR models to each country separately. We also stack the data from all countries together—equivalently, vectorize the matrix variate data—and fit a large ridge-regularized VAR model to the pooled series. From the MAR perspective, we further implement the unpenalized alternating least square (ALS) estimator of \cite{chen2021} as a benchmark. We also include our intermediate NKP initializations from \eqref{eq:init_AB} for reference.}
 As shown in \autoref{tab:app_pred}, while our penalized MAR models show slightly higher RMSE and CRPS than VAR benchmarks, they achieve substantial dimension reduction. This provides a favorable trade-off, where gains in parsimony and interpretability outweigh the marginal loss in accuracy.
 
% We fit the model and evaluate its one-step-ahead predictive performance on the last 10 observations as a held-out sample, with summary metrics, specifically root mean squared error (RMSE) and continuous ranked probability score (CRPS), reported in \autoref{tab:app_pred}. While our proposed penalized MAR models exhibit slightly weaker predictive performance compared to the VAR benchmarks, the substantial dimension reduction they achieve leads to a favorable trade-off overall, with gains in parsimony and interpretability that outweigh the marginal loss in prediction accuracy.

\begin{table}[htbp]
    \resizebox{\textwidth}{!}{%
\begin{tabular}{@{}cccccccccc@{}}
\toprule
\multirow{2}{*}{\begin{tabular}[c]{@{}c@{}}Model\\ Structure\end{tabular}} & \multirow{2}{*}{\begin{tabular}[c]{@{}c@{}}Individual\\ Ridge VAR\end{tabular}} & \multirow{2}{*}{\begin{tabular}[c]{@{}c@{}}Stacked\\ Ridge VAR\end{tabular}} & \multirow{2}{*}{\begin{tabular}[c]{@{}c@{}}Unpenalized\\ ALS\end{tabular}} & \multirow{2}{*}{\begin{tabular}[c]{@{}c@{}}NKP\\ Initialization\end{tabular}} & Low Rank $A$ & Low Rank $A$ & Low Rank $A$ & Group Sparse $A$ & Group Sparse $A$ \\ \cmidrule(lr){6-10}
&  &  &  &  & Low Rank $B$ & Sparse $B$ & Group Sparse $B$ & Low Rank $B$ & Group Sparse $B$ \\ \midrule
RMSE & 0.76 & 0.77 & 1.06 & 0.78 & 0.77 & 0.77 & 0.78 & 0.77 & 0.77 \\
CRPS & 10.55 & 10.69 & 14.87 & 10.87 & 10.87 & 10.86 & 10.83 & 10.75 & 10.81 \\
\bottomrule
\end{tabular}%
}
    \caption{Average prediction metrics of selected model structures}
    \label{tab:app_pred}
\end{table}

\begin{figure}[htb]
    \centering
    \resizebox{5.8in}{2.4in}{
    \includegraphics{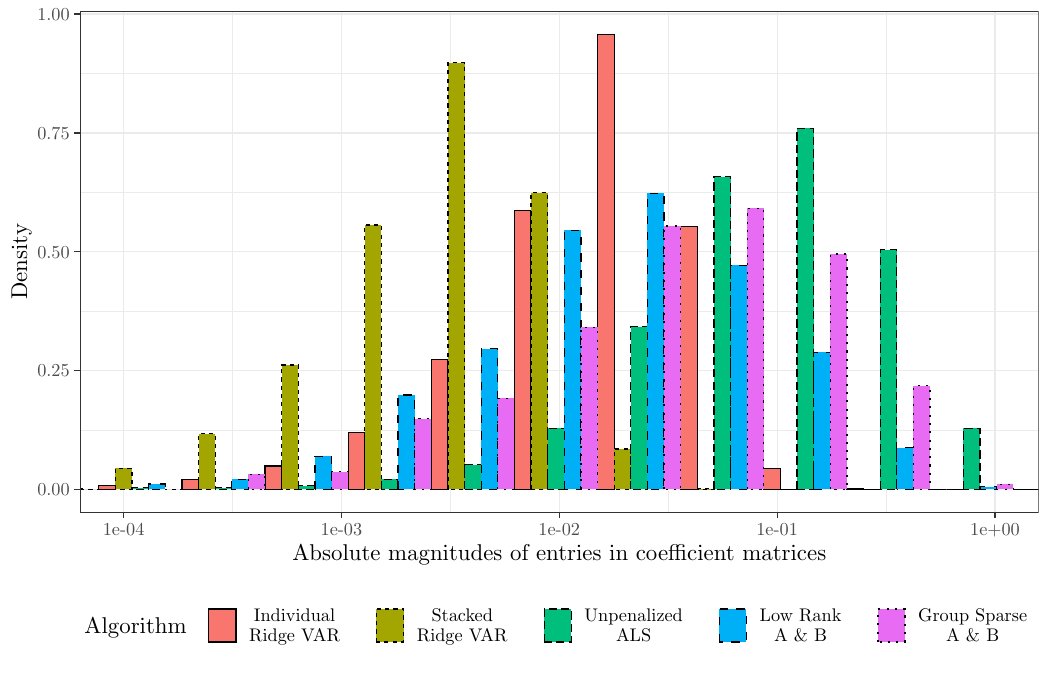}}
    \caption{Density histograms of estimated MAR coefficient magnitudes across models.}
    \label{fig:coef_magnitude}
\end{figure}

Furthermore, \autoref{fig:coef_magnitude} presents a density histogram of the estimated coefficient magnitudes. For group-sparse settings, we exclude zero entries to focus on the active signal. Notably, while the stacked VAR model slightly leads in predictive performance, its coefficients are predominantly $O(10^{-3})$, and the individual VAR model coefficients are $O(10^{-2})$. In contrast, for our penalized MAR models, the majority of estimated coefficients are on the order of $10^{-1}$ or larger, which substantially improves the interpretability of the underlying dynamics. These larger magnitudes provide a clear signal for the lead-lag dependence structure between countries (via $A$) and macroeconomic indicators (via $B$), whereas the very small VAR coefficients obscure the lead-lag dependence structure between countries and macroeconomic indicators, rendering a physical interpretation of the cross-country spillovers and variable-wise cross-temporal dynamics practically inaccessible.
The non-penalized (dense) MAR model \citep{chen2021} also yields coefficients of larger magnitude ($\geq 10^{-1}$);  however, this occurs at the cost of significantly degraded predictive performance, as evidenced in \autoref{tab:app_pred}.

\begin{figure}[htb]
    \centering
    \resizebox{5.8in}{2.8in}{
    \includegraphics{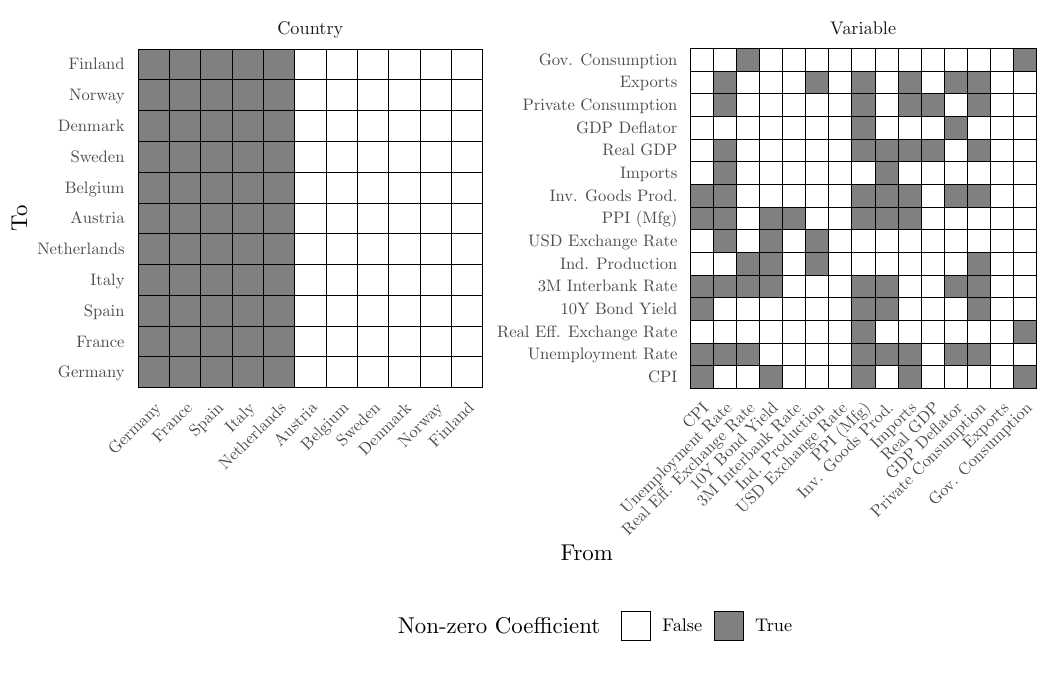}}
    \caption{Sparsity patterns of estimated coefficient matrices: group-sparse MAR model}
    \label{fig:app_nz}
\end{figure}

To further assess interpretability, we examine the group-sparse estimators by partitioning the 11 countries into two groups based on economic influence. The resulting sparsity patterns in \autoref{fig:app_nz} reveal a distinct hierarchical structure. Regarding the temporal dynamics, the estimated coefficients suggest that "core" economies exert a broad influence across the entire system. Simultaneously, individual variables are predominantly driven by their own lagged values, as evidenced by the concentrated nonzero anti-diagonal elements in the right panel of \autoref{fig:app_nz}.

\section{Conclusion}\label{sec:conc}
This paper presents a unified framework for the estimation of regularized Matrix Autoregressive (MAR) models in high-dimensional settings. We introduce a two-stage estimation procedure that combines high-quality initialization with an alternating least squares algorithm, effectively navigating the non-convex optimization landscape while accommodating various structural assumptions like sparsity and low-rankness. Our theoretical results establish that the resulting estimator achieves an ``oracle" statistical rate under various structural assumptions, such as sparsity and low-rankness. Empirical results on synthetic data and Eurozone macroeconomic indicators demonstrate that the model offers a superior trade-off between parsimony and predictive accuracy. Ultimately, the MAR framework significantly enhances interpretability by yielding well-defined lead-lag dependence structures between entities and variables.

The proposed framework extends naturally to several related model classes, including the higher-order MAR($d$) model 
$X_t = \sum_{i=1}^d A_i X_{t-i} B_i' + E_t$, 
the multiple-component lag-one MAR(1) model 
$X_t = \sum_{i=1}^d A_i X_{t-1} B_i' + E_t$, 
and the additive interaction model 
$X_t = A X_{t-1} + X_{t-1} B' + E_t$. 
These extensions can be accommodated through appropriate parameter concatenation; we defer the technical implementation details to \Cref{sec:ext} of the Supplement.

% \section{Disclosure statement}\label{disclosure-statement}

% The authors have the following conflicts of interest to declare (or
% replace with a statement that no conflicts of interest exist).

% \section{Data Availability Statement}\label{data-availability-statement}

% Deidentified data have been made available at the following URL: XX.

\phantomsection\label{supplementary-material}
\bigskip

\begin{center}

{\large\bf SUPPLEMENTARY MATERIAL}

\end{center}

\noindent The supplementary file includes proofs of the main theoretical results, together with a detailed discussion on, potential extensions and detailed discussions on model dimensions and assumptions.

\newpage

\bigskip
  \bigskip
  \bigskip
  \begin{center}
    {\LARGE\bf Supplement to ``High-Dimensional Matrix Autoregressions: A Unified Framework for Structured Regularization"}
\end{center}
  \medskip

\begin{appendix}
  \section{Convergence Properties of the Two Stage Algorithm}

In this section, we establish the convergence properties of the two-stage algorithm.

\subsection{Proof of \autoref{prop:suff_desc}}
The result follows immediately from the RSC condition as stated in \autoref{ass:RSC}. Especially, the optimality condition yields that
\[
\begin{aligned}
    g(\hat A_k, \hat B_k) - g(\hat A_{k+1}, \hat B_k) & \ge \alpha \gamma \kappa_B^2 q \|\hat A_k - \hat A_{k+1}\|_F^2,\\
    g(\hat A_{k+1}, \hat B_k) - g(\hat A_{k+1}, \hat B_{k+1}) & \ge \alpha \gamma \kappa_A^2 p \|\hat B_k - \hat B_{k+1}\|_F^2.
\end{aligned}
\]
Combining the two inequalities yield that for $c = \alpha \gamma \min(\kappa_B^2 q, \kappa_A^2 p)$, we obtain
\[
g(\hat A_k, \hat B_k) - g(\hat A_{k+1}, \hat B_{k+1}) \ge c (\|\hat A_k - \hat A_{k+1}\|_F^2 + \|\hat B_k - \hat B_{k+1}\|_F^2)
\]

\subsection{Proof of \autoref{prop:subgrad}}
Given the optimality condition of the $A$-update, namely $-f_A(\hat A_{k+1}, \hat B_k) \in \partial_A (\lambda_A P_A(\hat A_{k+1}))$, we can find the following subgradient
\[
\hat \xi_{k+1}^A = f_A(\hat A_{k+1}, \hat B_{k+1}) - f_A(\hat A_{k+1}, \hat B_k) \in \partial_A g(\hat A_{k+1}, \hat B_{k+1}).
\]
Analogously for the $B$-update,
\[
\hat \xi_{k+1}^B = 0 \in \partial_B g(\hat A_{k+1}, \hat B_{k+1}).
\]
Then, the first inequality follows from the continuity of the partial derivatives and the boundedness of the level sets. Indeed, set $\hat \Delta_{B,k} = \hat B_{k+1} - \hat B_k$ to obtain
\[
\begin{aligned}
& f_A(\hat A_{k+1}, \hat B_{k+1}) - f_A(\hat A_{k+1}, \hat B_k)\\
& \quad = \frac{2}{T} \sum_t (\hat A_{k+1} X_{t-1} \hat B_{k+1}' - X_t) \hat B_{k+1} X_{t-1}' - \frac{2}{T} \sum_t (\hat A_{k+1} X_{t-1} \hat B_k' - X_t) \hat B_k X_{t-1}'\\
& \quad = \frac{2}{T} \sum_t \hat A_{k+1} X_{t-1} (\hat B_{k+1}' \hat B_{k+1} - \hat B_k' \hat B_k) X_{t-1}' + \frac{2}{T} \sum_t X_{t} (\hat B_k - \hat B_{k+1}) X_{t-1}'\\
& \quad = \frac{2}{T} \sum_t \hat A_{k+1} X_{t-1} (\hat B_{k+1}' \hat \Delta_{B,k} + \hat \Delta_{B,k}' \hat B_k) X_{t-1}' - \frac{2}{T} \sum_t (A X_{t-1} B' + E_t) \hat \Delta_{B,k} X_{t-1}',
\end{aligned}
\]
and its Frobenius norm is upper bounded given the well-defined polynomial coefficients of $f(A, B)$ (using \Cref{ass:stationary,ass:bound_const}) and the optimization support (using \autoref{ass:parspace}),
\[
\|f_A(\hat A_{k+1}, \hat B_{k+1}) - f_A(\hat A_{k+1}, \hat B_k)\|_F \le (6 \kappa + 2) \sqrt{pq} \gamma \|\hat \Delta_{B,k}\|_F.
\]

The following definitions refer to properties of the objective function leveraged in the proof of the next result.

\begin{defn}[Semi-algebraic sets and functions]\label{def:semi_alg}
    A set $S \subseteq \mathbb{R}^n$ is called \textit{semi-algebraic} if it can be written as a finite union of sets of the form
    \[
    \{x \in \mathbb{R}^n: p_i(x) = 0, i = 1, \ldots, r, \ q_j(x) < 0, j = 1, \ldots, s \},
    \]
    where $p_i(x)$ and $q_j(x)$ are real polynomials. A function $f: \mathbb{R}^n \to \mathbb{R} \cup \{+\infty\}$ is call \textit{semi-algebraic} if its graph $\{(x, t) \in \mathbb{R}^{n+1}: f(x) = t\}$ is a semi-algebraic subset of $\mathbb{R}^n$.
\end{defn}

\begin{defn}[Kurdyka–Łojasiewicz (KL) property]\label{def:KL}
    The function $f: \mathbb{R}^n \to \mathbb{R} \cup \{+\infty\}$ is said to have \textit{Kurdyka–Łojasiewicz} (KL) property at $x^* \in \dom \partial f$, if there exist $\eta \in (0, +\infty]$, a neighborhood $U$ of $x^*$, and a continuous convave function $\varphi: [0, \eta) \to \mathbb{R}_+$, such that $\varphi(0) = 0$, $\varphi \in C^1(0, \eta)$, $\varphi'(s) > 0$ for all $s \in (0, \eta)$, and
    \[
    \varphi'(f(x) - f(x^*)) \dist(0, \partial f(x)) \ge 1
    \]
    for all $x \in U \cap \{x: f(x^*) < f(x) < f(x) + \eta\}$. Here $\dom \partial f = \{x: \partial f(x) \ne \emptyset\}$, and $\dist(x, S) = \inf_{y \in S} \|x - y\|$. If $f$ satisfies the KL property at every point in $\dom \partial f$, then $f$ is called a KL function.
\end{defn}

\subsection{Proof of \autoref{thm:converge}}

The convergence and first-order optimality of \autoref{algo:alt_opt} follow directly from the properties established in \Cref{prop:suff_desc,prop:subgrad}. Thus, it remains only to demonstrate that the objective function in \eqref{eq:obj_func} satisfies the Kurdyka–Łojasiewicz (KL) property \citep{attouch2010,attouch2013}. Once this condition is verified, the framework provided in these references guarantees that any sequence of iterates generated by \autoref{algo:alt_opt} is a Cauchy sequence that converges to a joint stationary point, regardless of the initialization.

In the context of the MAR(1) model, the objective function defined in \eqref{eq:obj_func} comprises a polynomial loss function $f(A, B)$ subject to \Cref{ass:stationary,ass:bound_const}, together with regularization functions of the general form $P_X$. According to \citealt[Section 4.3]{attouch2010}, such terms are prototypical examples of semi-algebraic functions. Because the class of semi-algebraic functions is closed under finite addition, it follows that the composite objective function in \eqref{eq:obj_func} is also semi-algebraic. Consequently, as noted in \citealt[Remark 4.4]{attouch2013}, the objective function inherently satisfies the Kurdyka–Łojasiewicz (KL) property.

\section{Statistical Guarantees for the Model Parameters}

\subsection{Proof of \autoref{prop:init_consistent}}

\subsubsection{Consistency of $\hat{C}$}
First note that the matrix $C = B \otimes A$ is defined in the space
\begin{equation}\label{eq:space_C}
    C \in \mathcal{S}_C \coloneqq \{B \otimes A: A \in \mathcal{S}_A, B \in \mathcal{S}_B\}.
\end{equation}
We can construct a penalty $P_C$ that is decomposable with respect to the subspace $\mathcal{S}_C$. Specifically, when $P_A$ and $P_B$ belong to the same norm family, then $P_C$ inherently remains within that family. In cases where they arise from different families, we propose using the \textit{Projective Tensor Norm} \textcolor{red}{\citep{Ryan2002}} to facilitate the theoretical analysis. For an arbitrary matrix $C \in \mathbb{R}^{pq \times pq}$, we define
\begin{equation}\label{eq:P_C}
    P_C(C) = \sup_{\substack{U: P_A^*(U) = 1\\V: P_B^*(V) = 1}} \langle  V \otimes U, C\rangle,
\end{equation}
where $P_A^*$ and $P_B^*$ denote the dual norms of $P_A$ and $P_B$, respectively. Consequently, for any $C \in \mathcal{S}_C$ that admits the Kronecker decomposition $C = B \otimes A$ as in \eqref{eq:space_C}, it follows that
\[
\begin{aligned}
P_C(C) & = \sup_{\substack{U: P_A^*(U) = 1\\V: P_B^*(V) = 1}} \langle  V \otimes U, B \otimes A\rangle\\
& = P_A(A) P_B(B)\\
& \le \Psi_A \Psi_B \|C\|_F.
\end{aligned}
\]
We then obtain the relation of \textit{Subspace Compatibility Constants} that $\Psi(\mathcal{S}_C, P) = \Psi_A \Psi_B$.

Denote $F(C) = \frac{1}{T} \sum_{t=1}^T \| \mathrm{vec}(X_t) - C \, \mathrm{vec}(X_{t-1}) \|_2^2$, which is well-defined under \Cref{ass:stationary,ass:bound_const}. Set $\Delta_C = \hat{C} - \bar{C}$. We obtain:
\[
\begin{aligned}
    0 & \ge F(\hat{C}) - F(\bar{C}) + \lambda_C (P_C(\hat{C}) - P_C(\bar{C}))\\
    & \ge \langle F_C(\bar{C}), \Delta_C \rangle + \alpha \gamma \|\Delta_C\|_F^2 + \lambda_C P_C(\Delta_{C, \mathcal{S}_C^\perp}) - \lambda_C P_C(\Delta_{C, \mathcal{S}_C})\\
    & \ge \alpha \gamma \|\Delta_C\|_F^2 - (\lambda_C + P_C^*(f_C(\bar{C}))) (P_C(\Delta_{C, \mathcal{S}_C})) + (\lambda_C - P_C^*(f_C(\bar{C}))) P_C(\Delta_{C, \mathcal{S}_C^\perp}),
\end{aligned}
\]
where the first inequality follows from the optimality of \eqref{eq:init_C}, the second inequality uses \autoref{ass:RSC} for the convexity of $F$ and the decomposability of penalty $P_C$, and the last inequality uses the dual norm definition. Then, with the choice of $\lambda_C \ge P_C^*(F_C(\bar{C}))$, we get
\[
\|\Delta_C\|_F \le \frac{2 \lambda_C \Psi_A \Psi_B}{\alpha \gamma}.
\]

Note that this is a deterministic statement; its probabilistic nature is implicit in the term $P_C^*(F_C(\bar{C}))$. By selecting a regularization paramter $\lambda_C$ that is sufficiently large—potentially diverging with respect to $(T, p, q)$—one can ensure that $\lambda_C \ge P_C^*(F_C(\bar{C}))$ holds with high-probability in practice.

Further, we observe that the relation $\Psi(\mathcal{S}_C, P) = \Psi_A \Psi_B$ holds whenever $P_C$ is defined as in \eqref{eq:P_C}. However, such a choice of $P_C$ is explicitly tractable only if $P_A$ and $P_B$ belong to the same norm family. When they arise from different families, the resulting penalty becomes difficult to implement within practical optimization procedures. For this reason, we retain the formulation \eqref{eq:P_C} for theoretical tractability, while adopting a more computationally efficient lasso-type norm for the actual implementation. As an illustrative example, when either $P_A$ or $P_B$ is the nuclear norm, one can still establish equivalence, up to logarithmic factors, by exploiting the fact that low-rank matrices belong to a weakly sparse class \citep{negahban2012,bai2023} under mild regularity conditions,
\[
\Psi(\mathcal{S}_C, P_C) \asymp \Psi_A \Psi_B,
\]
which preserves the essential scaling behavior required in \autoref{prop:init_consistent}.

\subsubsection{Consistency of $(\hat{A}_0, \hat{B}_0)$}

Denote by $\mathcal{R}$ the reshuffle operator in the NKP problem \citep{vanloan1993}, such that $\mathcal{R}(\bar{C}) = a b'$ where $a = \Vect(\bar{A})$ and $b = \Vect(\bar{B})$. In addition, $\sigma \coloneqq \|\mathcal{R}(\bar{C})\| = \|\mathcal{R}(\bar{C})\|_F = \|\bar{A}\|_F \|\bar{B}\|_F$.

Note the first half of \autoref{prop:init_consistent} implies that the error term $E \coloneqq \mathcal{R}(\hat{C}) - \mathcal{R}(\bar{C})$ satisfies $\|E\| \le \|E\|_F \precsim \frac{\lambda_C \Psi_A \Psi_B}{\alpha \gamma}$. The NKP problem then aims to find the best rank-one approximation of $\mathcal{R}(\hat{C}) \approx \hat a_0 \hat b_0'$, where $\hat a_0 = \Vect(\hat A_0)$ and $\hat b_0 = \Vect(\hat B_0)$. Additionally, we define  $\hat{\sigma} \coloneqq \|\mathcal{R}(\hat{C})\|$.

The Davis-Kahan theorem \citep{davis1970} then gives that
\[
|\sigma - \hat{\sigma}| \le \|E\|, \quad \|\frac{\bar{A}}{\|\bar{A}\|_F} - \frac{\hat A_0}{\|\hat A_0\|_F}\| \le \frac{\|E\|}{\sigma - \|E\|}, \quad \|\frac{\bar{B}}{\|\bar{B}\|_F} - \frac{\hat B_0}{\|\hat B_0\|_F}\| \le \frac{\|E\|}{\sigma - \|E\|},
\]
therefore $\sigma - \|E\| \le \hat{\sigma} \le \sigma + \|E\|$. Scaling appropriately by setting $\|\hat A_0\|_F = \sqrt{\frac{\hat\sigma \|\bar{A}\|_F}{\|\bar{B}\|_F}}$ and $\|\hat B_0\|_F = \sqrt{\frac{\hat\sigma \|\bar{B}\|_F}{\|\bar{A}\|_F}}$ for example, we then have 
\[
\begin{aligned}
    \|\bar{A} - \hat A_0\|_F & = \|\|\bar{A}\|_F (\frac{\bar{A}}{\|\bar{A}\|_F} - \frac{\hat A_0}{\|\hat A_0\|_F}) + \sqrt{\frac{\|\bar{A}\|_F}{\|\bar{B}\|_F}} (\sqrt{\sigma} - \sqrt{\hat{\sigma}}) \frac{\hat A_0}{\|\hat A_0\|_F} \|\\
    & \le \frac{\|\bar{A}\|_F \|E\|}{\sigma - \|E\|} + \sqrt{\frac{\|\bar{A}\|_F}{\|\bar{B}\|_F}} \frac{\|E\|}{\sqrt{\sigma} + \sqrt{\sigma - \|E\|}}\\
    & \precsim \frac{\|E\|}{\|\bar{B}\|_F},
\end{aligned}
\]
where the last inequality uses \Cref{ass:parspace} for the condition $\|\bar{A}\|_F \|\bar{B}\|_F \succsim \kappa \sqrt{pq} \succsim \frac{\lambda_C \Psi_A \Psi_B}{\alpha \gamma}$. Analogously, we get $\|\bar{B} - \hat B_0\|_F \precsim \frac{\|E\|}{\|\bar{A}\|_F}$. Hence, by combining the two inequalities, we obtain
\[
\begin{aligned}
\kappa_B^2 q \|\bar{A} - \hat A_0\|_F^2 + \kappa_A^2 p \|\bar{B} - \hat B_0\|_F^2 & \precsim \|\bar{B}\|_F^2 \|\bar{A} - \hat A_0\|_F^2 + \|\bar{A}\|_F^2 \|\bar{B} - \hat B_0\|_F^2\\
& \precsim \|E\|^2 \precsim \frac{4 \lambda_C^2 \Psi_A^2 \Psi_B^2}{\alpha^2 \gamma^2}.    
\end{aligned}
\]

If we implement the optional hard/soft thresholding, then the additional Frobenius error for $\bar{A} - \hat A_0$ is of the order 
\[
\|\delta_A\|_F \le \Psi(\mathbb{R}^{p\times p}, P_A) \times \frac{2 \lambda_C \Psi_A \Psi_B}{\alpha \gamma \kappa_B \Psi(\mathbb{R}^{p\times p}, P_A) \sqrt{q}} = \frac{2 \lambda_C \Psi_A \Psi_B}{\alpha \gamma \kappa_B \sqrt{q}},
\]
which coincides with the rate of $\frac{\|E\|}{\|\bar{B}\|_F}$. Note that by invoking \autoref{def:scc} for $X \in \mathcal{S}$, we get
\[
\|X\|_F = \sqrt{\langle X, X \rangle} \le \sqrt{P(X) P^*(X)} \le \sqrt{\Psi(\mathcal{S}, P) P^*(X) \|X\|_F} \Longrightarrow \|X\|_F \le \Psi(\mathcal{S}, P) P^*(X).
\]
Analogous calculations also apply $\bar{B} - \hat B_0$, leading directly to the final bound on the weighted sum.
% \[
% \begin{aligned}
%     0 & \ge g_0(A_0, B_0) - g_0(A, B)\\
%     & = \|A \otimes B - A_0 \otimes B_0\|_F^2 + 2 \langle A \otimes B - A_0 \otimes B_0, \hat{C} - C \rangle\\
%     & \qquad + \lambda_A (\|A_0\|_1 - \|A\|_1) + \lambda_B (\|B_0\|_1 - \|B\|_1)\\
%     & \ge \|A\|_F^2 \|\Delta_B\|_F^2 + \|\Delta_A\|_F^2 \|B_0\|_F^2 - 2 \left( \sqrt{q} \kappa_B \|\Delta_A\|_F + \sqrt{p} \kappa_A \|\Delta_B\|_F \right) \|\hat{C} - C\|_F\\
%     & \qquad - \lambda_A \|\Delta_A\|_1 - \lambda_B \|\Delta_B\|_1 - 2 \tr(A \Gamma_p \Gamma_p^{-1} \Delta_A') \tr(B_0' \Gamma_q \Gamma_q^{-1} \Delta_B)\\
%     & \ge (1 - \frac{1}{\alpha} (pq)^{-\eta}) (\|A\|_F^2 \|\Delta_A\|_F^2 + \|\Delta_A\|_F^2 \|B_0\|_F^2) - 3 \lambda_A \sqrt{s_A} \|\Delta_A\|_F - 3 \lambda_B \sqrt{s_B} \|\Delta_B\|_F.
% \end{aligned}
% \]
% Then by choosing $\lambda_A = \frac{\sqrt{p} \kappa_B}{\sqrt{s_A}} \|\hat{C} - C\|_F$ and $\lambda_B = \frac{\sqrt{q} \kappa_A}{\sqrt{s_B}} \|\hat{C} - C\|_F$, we arrive at the final rates using Cauchy-Schwartz.

\subsection{Proof of \autoref{prop:contract}}

We first present the following lemma establishing the Lipschitz continuity of the Hessian of the objective function $f(A, B)$ in \eqref{eq:obj_func}. The proof is omitted, as the result follows standard algebraic arguments using the definition of the Hessian.

\begin{lem}\label{lem:lip_cont}
    Given \Cref{ass:stationary,ass:bound_const,ass:parspace,ass:RSC}, the Hessian of the smooth least square objective function $f$ in \eqref{eq:obj_func} is Lipschitz continuous in $\mathcal{S}_A \times \mathcal{S}_B$; specifically, there exists constant $\mu > 0$, such that for two arbitrary pairs $(A_1, B_1), (A_2, B_2) \in \mathcal{S}_A \times \mathcal{S}_B$,
    \[
    \begin{aligned}
        \|H_{AA}(A_1, B_1) - H_{AA}(A_2, B_2)\| & \le \mu \gamma \kappa_B \sqrt{q} \|B_1 - B_2\|_F,\\
        \|H_{BB}(A_1, B_1) - H_{BB}(A_2, B_2)\| & \le \mu \gamma \kappa_A \sqrt{p} \|A_1 - A_2\|_F,\\
        \|H_{AB}(A_1, B_1) - H_{AB}(A_2, B_2)\| & \le \mu \gamma \kappa_B \sqrt{q} \|A_1 - A_2\|_F + \mu \gamma \kappa_A \sqrt{p} \|B_1 - B_2\|_F.
    \end{aligned}
    \]
\end{lem}

Returning to the proof of \autoref{prop:contract}, 
the optimality of the $A$-update yields
\[
f_A(\hat{A}_{k+1}, \hat{B}_k) + \lambda_A \zeta_{k+1}^A = 0,
\]
where $\zeta_{k+1}^A$ is a subgradient of the penalty $P_A(A)$ at $\hat{A}_{k+1}$. With a slight abuse of notation, we apply the vectorization operator $\Vect(\cdot)$, to implicitly treat both $f_A$ and $\zeta$ as vector-valued quantities. Defining the error vectors $\epsilon_k^A = \Vect(\hat{A}_k - \bar{A})$ and $\epsilon_k^B = \Vect(\hat{B}_k - \bar{B})$, we can perform a Taylor expansion of $f_A$ in a neighborhood of the true parameters $(\bar{A}, \bar{B})$. By leveraging the  Lipschitz-continuity of the Hessian established in \autoref{lem:lip_cont}, we obtain
\[
0 = f_A(\bar{A}, \bar{B}) + \bar{H}_{AA} \epsilon_{k+1}^A + \bar{H}_{AB} \epsilon_k^B + \lambda_A \zeta_{k+1}^A + R_A
\]
% \[
% \begin{aligned}
%     0 & = f_A(A, B) + H_{AA} \epsilon_{k+1}^A + H_{AB} \epsilon_k^B + \lambda_A \zeta_{k+1}^A + \mu R_A\\
%     & = \frac{2}{T} \sum_t \Vect(E_t B X_{t-1}') + H_{AA} \epsilon_{k+1}^A + H_{AB} \epsilon_k^B + \lambda_A \zeta_{k+1}^A + \mu R_A.
% \end{aligned}
% \]
where the remainder term $R_A \in \mathbb{R}^{p^2}$ satisfies
\[
\|R_A\| = \mu \gamma O(\kappa_B \sqrt{q} \|\epsilon_{k+1}^A\| \|\epsilon_k^B\| + \kappa_A \sqrt{p} \|\epsilon_k^B\|^2).
\]
% Using \eqref{eq:dev_bnds}, we have the high probability deviation bound $\|\frac{2}{T} \sum_t \Vect(E_t B X_{t-1}')\|_\infty \le c \phi \kappa_B \sqrt{\frac{q \log(pq)}{T}}$ for some constant $c$.
Next, we define the transformed error vectors $\hat{\epsilon}_{k}^A = \bar{H}_{AA}^{1/2} \epsilon_k^A$, $\hat{\epsilon}_k^B = \bar{H}_{BB}^{1/2} \epsilon_k^B$. Selecting $\lambda_A \ge P_A^*(f_A(\bar{A}, \bar{B}))$, taking the inner product with $\epsilon_{k+1}^A$, and using \Cref{ass:RSC} alongside the Cauchy-Schwartz inequality yields $\|\epsilon_{k}^A\| \le \frac{\|\hat{\epsilon}_{k}^A\|}{\sqrt{\alpha \gamma \kappa_B^2 q}}$, $\|\epsilon_{k}^B\| \le \frac{\|\hat{\epsilon}_{k}^B\|}{\sqrt{\alpha \gamma \kappa_A^2 p}}$, $\|R_A\| = \mu \|\hat{\epsilon}_k^B\| O(\frac{\|\hat{\epsilon}_{k+1}^A\| + \|\hat{\epsilon}_k^B\|}{\alpha \kappa_A \sqrt{p}})$ and
\begin{equation}\label{eq:epsilon_A}
    \|\hat{\epsilon}_{k+1}^A\| \le \|\bar{H}_{AA}^{-1/2} \bar{H}_{AB} \bar{H}_{BB}^{-1/2}\| \|\hat{\epsilon}_k^B\| + \frac{2 \lambda_A \Psi_A}{\sqrt{\alpha\gamma \kappa_B^2 q}} + \frac{\|R_A\|}{\sqrt{\alpha \gamma \kappa_B^2 q}}.
\end{equation}
Analogously for the optimization problem with respect to $B$, and selecting $\lambda_B \ge P^*_B(f_B(\bar{A}, \bar{B}))$, we get
\begin{equation}\label{eq:epsilon_B}
    \|\hat{\epsilon}_{k+1}^B\| \le \|\bar{H}_{AA}^{-1/2} \bar{H}_{AB} \bar{H}_{BB}^{-1/2}\| \|\hat{\epsilon}_{k+1}^A\| + \frac{2 \lambda_B \Psi_B}{\sqrt{\alpha \gamma \kappa_A^2 p}} + \frac{\|R_B\|}{\sqrt{\alpha \gamma \kappa_A^2 p}},
\end{equation}
where $R_B$ is the remainder of the Taylor expansion of $f_B$ that satisfies $\|R_B\| = \mu \|\hat{\epsilon}_{k+1}^A\| O(\frac{\|\hat{\epsilon}_{k+1}^A\| + \|\hat{\epsilon}_{k+1}^B\|}{\alpha \kappa_B \sqrt{q}})$. Combining inequalities \eqref{eq:epsilon_A}, \eqref{eq:epsilon_B} and \eqref{eq:contraction_factor}, we ontain
\[
\|\hat{\epsilon}_{k+1}^A\| + \|\hat{\epsilon}_{k+1}^B\| \le \tau
(\|\hat{\epsilon}_k^A\| + \|\hat{\epsilon}_k^B\|) + \frac{4 \lambda_A \Psi_A}{\sqrt{\alpha\gamma \kappa_B^2 q}} + \frac{4 \lambda_B \Psi_B}{\sqrt{\alpha \gamma \kappa_A^2 p}} + (\frac{\|R_A\|}{\sqrt{\alpha \gamma \kappa_B^2 q}} + \frac{\|R_B\|}{\sqrt{\alpha \gamma \kappa_A^2 p}}).
\]
Then, in order to establish the final result, note that from \autoref{prop:init_consistent} (using \Cref{ass:stationary,ass:parspace,ass:bound_const}), we get
\begin{equation}\label{eq:first_term}
    \|\hat{\epsilon}_0^A\| + \|\hat{\epsilon}_0^B\| \le \sqrt{2 \gamma (\kappa_B^2 q \|\hat{A}_0 - \bar{A}\|_F^2 + \kappa_A^2 p \|\hat{B}_0 - \bar{B}\|_F^2)} \precsim \frac{\lambda_C \Psi_A \Psi_B}{\alpha \sqrt{\gamma}}.
\end{equation}
Further, given that $\lambda_A \precsim \kappa_B \sqrt{q} \Psi_B \lambda_C / \sqrt{\alpha}$ and $\lambda_B \precsim \kappa_A \sqrt{p} \Psi_A \lambda_C / \sqrt{\alpha}$, we obtain
% if we choose the lower limits for $\lambda_A$ and $\lambda_B$, then
\begin{equation}\label{eq:second_term}
    \frac{2}{1 - \tau} (\frac{\lambda_A \Psi_A}{\sqrt{\alpha\gamma \kappa_B^2 q}} + \frac{\lambda_B \Psi_B}{\sqrt{\alpha \gamma \kappa_A^2 p}}) = o(\frac{\lambda_C \Psi_A \Psi_B}{\alpha \sqrt{\gamma}}).
\end{equation}
It then suffices to show that the remainder terms $(R_A, R_B)$ are negligible compared to $\|\hat{\epsilon}_0^A\| + \|\hat{\epsilon}_0^B\|$. Given that $\alpha^2 \gamma^2 \kappa^2 p q \succsim \lambda_C^2 \Psi^2_A \Psi^2_B$, we have
\begin{equation}\label{eq:third_term}
    \frac{\|R_A\|}{\sqrt{\alpha \gamma \kappa_B^2 q}} + \frac{\|R_B\|}{\sqrt{\alpha \gamma \kappa_A^2 p}} = o(\|\hat\epsilon_k^A\| + \|\hat\epsilon_k^B\| + \|\hat\epsilon_{k+1}^A\| + \|\hat\epsilon_{k+1}^B\|).
\end{equation}
Hence, for some constant $\omega > 0$, combining \eqref{eq:first_term}, \eqref{eq:second_term}, and \eqref{eq:third_term}, the contraction property
\[
\|\Delta_A\|_{H_{AA}} + \|\Delta_B\|_{H_{BB}} \le \frac{\omega \lambda_C \Psi_A \Psi_B}{\alpha \sqrt{\gamma}}
\]
holds through induction.

Finally, if we further impose $\alpha^2 \gamma^2 O_{\min}(p, q) \succsim \lambda_C^2 \Psi^2_A \Psi^2_B$, we get
\[
\|\Delta_A\|_F^2 \le \frac{\|\Delta_A\|_{H_{AA}}^2}{\alpha \gamma \kappa_B^2 q} \le \frac{\omega^2 \lambda_C^2 \Psi_A^2 \Psi_B^2}{\alpha^3 \gamma^2 \kappa_B^2 q} \le \frac{\omega^2 p}{\alpha \kappa_B^2 q},
\]
and analogously
\[
\|\Delta_B\|_F^2 \le \frac{\omega^2 q}{\alpha \kappa_A^2 p}.
\]

\subsection{Proof of \autoref{thm:unified_consist}}
Denote by $\Delta_A = \hat{A} - \bar{A}$ and $\Delta_B = \hat{B} - \bar{B}$, and
\[
\mathbf{\Delta}_t \coloneqq \hat{A} X_{t-1} \hat{B}' - \bar{A} X_{t-1} \bar{B}' = \hat{A} X_{t-1} \Delta_B' + \Delta_A X_{t-1} \bar{B}' = \bar{A} X_{t-1} \Delta_B' + \Delta_A X_{t-1} \hat{B}'.
\]
The optimality of the objective function implies,
\begin{equation}\label{eq:essential_ineq}
\begin{aligned}
    0 & \ge g(\hat{A}, \hat{B}) - g(\bar{A}, \bar{B})\\
    & \ge f(\hat{A}, \hat{B}) - f(\bar{A}, \bar{B}) + \lambda_A (P_A(\hat{A}) - P_A(\bar{A})) + \lambda_B (P_B(\hat{B}) - P_B(\bar{B}))\\
    & \ge \alpha \gamma \kappa_B^2 q \|\Delta_A\|_F^2 + \alpha \gamma \kappa_A^2 p \|\Delta_B\|_F^2 + \lambda_A (P_A(\hat{A}) - P_A(\bar{A})) + \lambda_B (P_B(\hat{B}) - P_B(\bar{B}))\\
    & \qquad + \begin{cases}
        \langle f_A(\bar{A}, \bar{B}), \Delta_A \rangle + \langle f_B(\hat{A}, \bar{B}), \Delta_B \rangle\\
        \langle f_A(\bar{A}, \hat{B}), \Delta_A \rangle + \langle f_B(\bar{A}, \bar{B}), \Delta_B \rangle\\
        \frac{1}{2} \left( \langle f_A(\bar{A}, \bar{B}) + f_A(\bar{A}, \hat{B}), \Delta_A \rangle + \langle f_B(\bar{A}, \bar{B}) + f_B(\hat{A}, \bar{B}), \Delta_B \rangle \right),
    \end{cases}
\end{aligned}
\end{equation}
where the last inequality uses \Cref{ass:RSC}.

In particular, note that
\[
\begin{aligned}
    |\langle f_B(\hat{A}, \bar{B}), \Delta_B \rangle| & = |\langle \frac{1}{T} \sum_t (\hat{A} X_{t-1} \bar{B}' - X_t)' \hat{A} X_{t-1}, \Delta_B \rangle|\\
    & = |\langle \frac{1}{T} \sum_t \bar{B} X_{t-1}' \Delta_A' (\bar{A} + \Delta_A) X_{t-1}, \Delta_B \rangle - \langle \frac{1}{T} \sum_t E_t' \hat{A} X_{t-1}, \Delta_B \rangle|\\
    & \le P_A(\Delta_A) P_B(\Delta_B) \left( P_C^* \left((I \otimes \bar{A}) (\hat{\Gamma} - \Gamma) (\bar{B}' \otimes I) \right) + P_C^*(\hat{\Xi}) \right)\\
    & \qquad + P_A(\Delta_A) P_B(\Delta_B) P_C^*\left((I \otimes \bar{A}) \Gamma (\bar{B}' \otimes I) \right)\\
    & \qquad + \|\Delta_A\|_F^2 P_B(\Delta_B) \max_{\substack{u, v \in \mathbb{R}^p\\\|u\| = \|v\| = 1}} P_B^*((I \otimes u') \hat{\Gamma} (\bar{B}' \otimes v))\\
    & \qquad + P_B(\Delta_B) P_B^*(f_B(\bar{A}, \bar{B})).,
\end{aligned}
\]
leveraging \eqref{eq:P_C} that $P_C(B \otimes A) = P_A(A) P_B(B)$ and the dual norm definitions. Analogously,
\[
\begin{aligned}
    |\langle f_A(\bar{A}, \hat{B}), \Delta_A \rangle| & \le P_A(\Delta_A) P_B(\Delta_B) \left( P_C^* \left((I \otimes \bar{A}) (\hat{\Gamma} - \Gamma) (\bar{B}' \otimes I) \right) + P_C^*(\hat{\Xi}) \right)\\
    & \qquad + P_A(\Delta_A) P_B(\Delta_B) P_C^*\left((I \otimes \bar{A}) \Gamma (\bar{B}' \otimes I) \right)\\
    & \qquad + \|\Delta_B\|_F^2 P_A(\Delta_A) \max_{\substack{u, v \in \mathbb{R}^q\\\|u\| = \|v\| = 1}} P_A^*((u' \otimes \bar{A}) \hat{\Gamma} (v \otimes I))\\
    & \qquad + P_A(\Delta_A) P_A^*(f_A(\bar{A}, \bar{B})).
\end{aligned}
\]

Then, given the decomposability and the subspace compatibility constants and since $\bar{A}, \hat{A} \in \mathcal{S}_A$, we obtain
\[
P_A(\Delta_A) \le P_A(\Delta_{A, \Pi(\hat{A})}) + P_A(\Delta_{A,\Pi(\bar{A})}) \le \sqrt{2} \Psi_A \|\Delta_A\|_F,
\]
where $\Pi(A)$ and $\Pi(\hat{A})$ are the active subspaces corresponding to $A$ and $\hat{A}$, respectively. Similarly,
\[
P_B(\Delta_B) \le \sqrt{2} \Psi_B \|\Delta_B\|_F.
\]

Under \Cref{ass:parspace,ass:bound_const} and the inequalities established in  \autoref{prop:contract} (using \Cref{ass:stationary,ass:parspace,ass:bound_const,ass:RSC}), we can then select
\[
\begin{aligned}
    \lambda_A & \ge P_A^*(f_A(\bar{A}, \bar{B})) + \frac{\|\Delta_B\|_F^2}{2} \max_{\substack{u,v \in \mathbb{R}^q\\\|u\| = \|v\| = 1}} P_A^*((u' \otimes \bar{A}) \hat{\Gamma} (v \otimes I))\\
    & \qquad + \frac{\sqrt{2}}{2} \Psi_B \|\Delta_B\|_F \left( P_C^*(\hat{\Xi}) + P_C^*((I \otimes \bar{A}) (\hat{\Gamma} - \Gamma) (\bar{B}' \otimes I)) + P_C^*((I \otimes \bar{A}) \Gamma (\bar{B}' \otimes I)) \right)\\
    & \ge P_A^*(f_A(\bar{A}, \bar{B})) + \frac{\omega^2 q}{2 \alpha \kappa_A^2 p} \max_{\substack{u,v \in \mathbb{R}^q\\\|u\| = \|v\| = 1}} P_A^*((u' \otimes \bar{A}) \hat{\Gamma} (v \otimes I))\\
    & \qquad + \sqrt{\frac{\omega^2 q}{2 \alpha \kappa_A^2 p}} \Psi_B \left( P_C^*(\hat{\Xi}) + P_C^*((I \otimes \bar{A}) (\hat{\Gamma} - \Gamma) (\bar{B}' \otimes I)) + P_C^*((I \otimes \bar{A}) \Gamma (\bar{B}' \otimes I)) \right)
\end{aligned}
\]
and
\[
\begin{aligned}
    \lambda_B & \ge P_B^*(f_B(\bar{A}, \bar{B})) + \frac{\omega^2 p}{2 \alpha \kappa_B^2 q} \max_{\substack{u,v \in \mathbb{R}^q\\\|u\| = \|v\| = 1}} P_B^*((I \otimes u') \hat{\Gamma} (\bar{B}' \otimes v))\\
    & \qquad + \sqrt{\frac{\omega^2 p}{2 \alpha \kappa_B^2 q}} \Psi_A \left( P_C^*(\hat{\Xi}) + P_C^*((I \otimes \bar{A}) (\hat{\Gamma} - \Gamma) (\bar{B}' \otimes I)) + P_C^*((I \otimes \bar{A}) \Gamma (\bar{B}' \otimes I)) \right),
\end{aligned}
\]
such that based on the norm decomposability, plugging $\lambda_A$ and $\lambda_B$ back into \eqref{eq:essential_ineq}, we obtain
\[
\alpha \gamma \kappa_B^2 q \|\Delta_A\|_F^2 + \alpha \gamma \kappa_A^2 p \|\Delta_B\|_F^2 \le 2 \lambda_A \Psi_A \|\Delta_A\|_F + 2 \lambda_B \Psi_B \|\Delta_B\|_F.
\]
Finally, an application of the Cauchy-Schwarz inequality yields
\[
\kappa_B^2 q \|\Delta_A\|_F^2 + \kappa_A^2 p \|\Delta_B\|_F^2 \le \frac{4 \lambda_A^2 \Psi^2_A}{\alpha^2 \gamma^2 \kappa_B^2 q} + \frac{4 \lambda_B^2 \Psi^2_B}{\alpha^2 \gamma^2 \kappa_A^2 p}.
\]

\subsection{Proof of \autoref{cor:sparse}}
The proof of the corollary relies primarily on evaluating the corresponding dual norms. In both the sparse and group-sparse settings, the dual norms $P_A^*$, $P_B^*$ and $P_C^*$ all correspond to the element-wise maximum norm of the matrices. Consequently, under \Cref{ass:parspace,ass:bound_const}, the following dual norms admit deterministic bounds
\begin{equation}\label{eq_sparse}
\begin{aligned}
    & \max_{\substack{u,v \in \mathbb{R}^q\\\|u\| = \|v\| = 1}} P_A^*((u' \otimes \bar{A}) \hat{\Gamma} (v \otimes I)) \le \gamma \kappa_A, \qquad \max_{\substack{u,v \in \mathbb{R}^p\\\|u\| = \|v\| = 1}} P_B^*((I \otimes u') \hat{\Gamma} (\bar{B}' \otimes v)) \le \gamma \kappa_B,\\
    & P_C^*((I \otimes \bar{A}) \Gamma (\bar{B}' \otimes I)) = \|(I \otimes \bar{A}) \Gamma (\bar{B}' \otimes I)\|_\infty \le \eta \kappa \gamma (pq)^{-1/2},
\end{aligned}
\end{equation}
where the final inequality follows by additionally invoking \autoref{ass:inco}. Further, with high probability, the remaining terms satisfy
\begin{equation}\label{eq_sparse1}
\begin{aligned}\
    P_A^*(f_A(\bar{A}, \bar{B})) & = \|\frac{1}{T} \sum_t X_{t-1} \bar{B}' E_t'\|_\infty \precsim \phi \kappa_B \sqrt{\frac{q \log(pq)}{T}},\\
    P_B^*(f_B(\bar{A}, \bar{B})) & = \|\frac{1}{T} \sum_t X_{t-1}' \bar{A}' E_t\|_\infty \precsim \phi \kappa_A \sqrt{\frac{p \log(pq)}{T}},\\
    P_C^*(\hat{\Xi}) & = \|\frac{1}{T} \sum_t \Vect(E_t) \Vect(X_{t-1})' \|_\infty \precsim \phi \sqrt{\frac{\log(pq)}{T}},\\
    P_C^*((I \otimes \bar{A}) (\hat{\Gamma} - \Gamma) (\bar{B}' \otimes I)) & = \|(I \otimes \bar{A}) (\sum_t \frac{\Vect(X_{t-1}) \Vect(X_{t-1})'}{T} - \Gamma) (\bar{B}' \otimes I)\|_\infty \precsim \phi \kappa \sqrt{\frac{\log(pq)}{T}}.
\end{aligned}
\end{equation}
"The first two inequalities follow directly from the results in \autoref{prop:dev_bound} under \Cref{ass:stationary,ass:parspace}, provided that $T O_{\min}(p, q) \succsim \log(pq)$. The latter two inequalities hold under the condition $T \succsim \log(pq)$; for a detailed derivation of these bounds, we refer the reader to \cite{basu2015}.

Finally, substituting the bounds from \eqref{eq_sparse} and \eqref{eq_sparse1} into \eqref{eq:est_error} of \Cref{thm:unified_consist} and applying the Cauchy-Schwarz inequality, we obtain
\[
\begin{aligned}
    \lambda_A^2 & \precsim \frac{\phi^2 \kappa_B^2 q \log(pq)}{T} + \frac{\omega^4 \gamma^2 q^2}{\alpha^2 \kappa_A^2 p^2} + \frac{\eta^2 \omega^2 \gamma^2 \kappa_B^2 \Psi_B^2}{\alpha p^2} + \frac{\phi^2 \omega^2 \Psi_B^2 q \log(pq)}{\alpha \kappa_A^2 p T},\\
    \lambda_B^2 & \precsim \frac{\phi^2 \kappa_A^2 p \log(pq)}{T} + \frac{\omega^4 \gamma^2 p^2}{\alpha^2 \kappa_B^2 q^2} + \frac{\eta^2 \omega^2 \gamma^2 \kappa_A^2 \Psi_A^2}{\alpha q^2} + \frac{\phi^2 \omega^2 \Psi_A^2 p \log(pq)}{\alpha \kappa_B^2 q T}.
\end{aligned}
\]
In bounding the remaining terms, we leverage the fact that $\frac{(1 + \kappa)^2}{\kappa^2} = O(1)$.

\subsection{Proof of \autoref{cor:low_rank}}

In the low-rank setting, the dual norms
$P_A^*$ and $P_B^*$ correspond to the spectral norm and we get
 \[
P_C^*(X) = \max_{\substack{u_1, v_1 \in \mathbb{R}^p\\u_2, v_2 \in \mathbb{R}^q\\\|u_1\| = \|v_1\| = \|u_2\| = \|v_2\| = 1}} (u_2' \otimes u_1') X (v_2 \otimes v_1) \le \|X\|.
\]
Then, invoking \Cref{ass:parspace,ass:bound_const}, the dual norms can be bounded as follows:
\begin{equation}\label{eq_lowrank}
\begin{aligned}
    & \max_{\substack{u,v \in \mathbb{R}^q\\\|u\| = \|v\| = 1}} P_A^*((u' \otimes \bar{A}) \hat{\Gamma} (v \otimes I)) \le \gamma \kappa_A, \qquad \max_{\substack{u,v \in \mathbb{R}^p\\\|u\| = \|v\| = 1}} P_B^*((I \otimes u') \hat{\Gamma} (\bar{B}' \otimes v)) \le \gamma \kappa_B,\\
    & P_C^*((I \otimes \bar{A}) \Gamma (\bar{B}' \otimes I)) = \|(I \otimes \bar{A}) \Gamma (\bar{B}' \otimes I)\| \le \kappa \gamma,
\end{aligned}
\end{equation}
and hence with high probability we get
\begin{equation}\label{eq_lowrank1}
\begin{aligned}
    & P_A^*(f_A(\bar{A}, \bar{B})) && \precsim \phi \kappa_B \sqrt{\frac{p q}{T}},\\
    & P_B^*(f_B(\bar{A}, \bar{B})) && \precsim \phi \kappa_A \sqrt{\frac{p q}{T}},\\
    & P_C^*(\hat{\Xi}) && \precsim \phi \sqrt{\frac{p+q}{T}},\\
    & P_C^*((I \otimes \bar{A}) (\hat{\Gamma} - \Gamma) (\bar{B}' \otimes I)) && \precsim \phi \kappa \sqrt{\frac{p+q}{T}}.
\end{aligned}
\end{equation}
Through algebraic manipulation, the first two inequalities can be shown to coincide with the spectral norm bounds in \autoref{prop:dev_bound} under \Cref{ass:stationary,ass:parspace}, provided that $T p \succsim q$ and $T q \succsim p$ respectively. To establish the latter two inequalities, we consider the product of $\epsilon$-nets of the unit spheres in $\mathbb{R}^p$ and $\mathbb{R}^q$. This product net has a cardinality on the order of $\exp(p) \exp(q)$, which dictates the scaling requirement $T \succsim p + q$; see \cite{basu2015} for further details.

Finally, plugging the above inequalities \eqref{eq_lowrank} and \eqref{eq_lowrank1} into \eqref{eq:est_error} of \Cref{thm:unified_consist} and leveraging the Cauchy Schwartz inequality, we obtain
\[
\begin{aligned}
    \lambda_A^2 & \precsim \frac{\phi^2 \kappa_B^2 p q}{T} + \frac{\omega^4 \gamma^2 q^2}{\alpha^2 \kappa_A^2 p^2} + \frac{\eta^2 \omega^2 \gamma^2 \kappa_B^2 \Psi_B^2}{\alpha p^2} + \frac{\phi^2 \omega^2 \Psi_B^2 (p + q)}{\alpha \kappa_A^2 p T},\\
    \lambda_B^2 & \precsim \frac{\phi^2 \kappa_A^2 p q}{T} + \frac{\omega^4 \gamma^2 p^2}{\alpha^2 \kappa_B^2 q^2} + \frac{\eta^2 \omega^2 \gamma^2 \kappa_A^2 \Psi_A^2}{\alpha q^2} + \frac{\phi^2 \omega^2 \Psi_A^2 \log(pq)}{\alpha \kappa_B^2 q T}.
\end{aligned}
\]

\subsection{Proof of \autoref{cor:mixed}}
In the setting with mixed constraints, $P_A^*$ corresponds to the max-entry norm, $P_B^*$ to the spectral norm, and
\[
P_C^*(X) = \max_{\substack{e_i, e_j \in \mathbb{R}^p\\u, v \in \mathbb{R}^q, \|u\| = \|v\| = 1}} (u' \otimes e_i') X (v \otimes e_j).
\]
Then, under \Cref{ass:parspace,ass:bound_const}, the dual norms can be bounded as
\begin{equation}\label{eq_mixed}
\begin{aligned}
    & \max_{\substack{u,v \in \mathbb{R}^q\\\|u\| = \|v\| = 1}} P_A^*((u' \otimes \bar{A}) \hat{\Gamma} (v \otimes I)) \le \gamma \kappa_A, \qquad \max_{\substack{u,v \in \mathbb{R}^p\\\|u\| = \|v\| = 1}} P_B^*((I \otimes u') \hat{\Gamma} (\bar{B}' \otimes v)) \le \gamma \kappa_B,\\
    & P_C^*((I \otimes \bar{A}) \Gamma (\bar{B}' \otimes I)) = \max_{e_i, e_j \in \mathbb{R}^p} \|(I \otimes e_i' \bar{A}) \Gamma (\bar{B}' \otimes e_j)\| \le \eta \kappa \gamma \sqrt{\frac{q}{p}},
\end{aligned}
\end{equation}
where the last inequality additionally uses \autoref{ass:inco}. Consequently, with high probability, the other terms satisfy
\begin{equation}\label{eq_mixed1}
\begin{aligned}
    & P_A^*(f_A(\bar{A}, \bar{B})) && \precsim \phi \kappa_B \sqrt{\frac{q \log(pq)}{T}},\\
    & P_B^*(f_B(\bar{A}, \bar{B})) && \precsim \phi \kappa_A \sqrt{\frac{p q}{T}},\\
    & P_C^*(\hat{\Xi}) && \precsim \phi \sqrt{\frac{q + \log(pq)}{T}},\\
    & P_C^*((I \otimes \bar{A}) (\hat{\Gamma} - \Gamma) (\bar{B}' \otimes I)) && \precsim \phi \kappa \sqrt{\frac{q + \log(pq)}{T}}.
\end{aligned}
\end{equation}
According to \Cref{prop:dev_bound} (using \Cref{ass:stationary,ass:parspace}), the first two inequalities hold when $T q \succsim \log(pq)$ and $T p \succsim q$ respectively. The latter two inequalities follow from a union bound over the product of the standard basis in $\mathbb{R}^p$ and an $\epsilon$-net of the unit sphere in $\mathbb{R}^q$, whose cardinality is of order $p \exp(q)$, therefore requiring the scaling $T \succsim q + \log(pq)$.

Then, plugging the above inequalities \eqref{eq_mixed} and \eqref{eq_mixed1} into \eqref{eq:est_error} of \Cref{thm:unified_consist} and applying the Cauchy Schwartz inequality, we get
\[
\begin{aligned}
    \lambda_A^2 & \precsim \frac{\phi^2 \kappa_B^2 q \log(pq)}{T} + \frac{\omega^4 \gamma^2 q^2}{\alpha^2 \kappa_A^2 p^2} + \frac{\eta^2 \omega^2 \gamma^2 \kappa_B^2 \Psi_B^2 q^2}{\alpha p^2} + \frac{\phi^2 \omega^2 \Psi_B^2 (q + \log(pq))}{\alpha \kappa_A^2 p T},\\
    \lambda_B^2 & \precsim \frac{\phi^2 \kappa_A^2 p q}{T} + \frac{\omega^4 \gamma^2 p^2}{\alpha^2 \kappa_B^2 q^2} + \frac{\eta^2 \omega^2 \gamma^2 \kappa_A^2 \Psi_A^2}{\alpha} + \frac{\phi^2 \omega^2 \Psi_A^2 \log(pq)}{\alpha \kappa_B^2 q T}.
\end{aligned}
\]

\subsection{Proof of \autoref{lem:sparse_oracle}}

Let $C > 0$ be a constant to be specified later. Depending on whether the setting is sparse or group sparse, let $\Psi_A \in \{\sqrt{s_A}, \sqrt{m_A g_A}\}$ and $\Psi_B \in  \{ \sqrt{s_B}, \sqrt{m_B g_B}\}$, respectively. We then define the spaces $\mathcal{A}_p$ and $\mathcal{B}_q$ as follows:
\begin{align*}
    \mathcal{A}_p &:= \left\{ M \in \mathbb{R}^{p \times p} \mid \|M\|_F = \frac{C\phi}{\alpha \gamma}\sqrt{\frac{\Psi_A^2 \log(pq)}{qT\kappa_B^2}} \right\}, \\
    \mathcal{B}_q &:= \left\{ N \in \mathbb{R}^{q \times q} \mid \|N\|_F = \frac{C\phi}{\alpha \gamma} \sqrt{ \frac{\Psi_B^2 \log(pq)}{pT\kappa_A^2}} \right\}.
\end{align*}
Following \cite{Fan01122001}, it is sufficient to show that for $\Delta_A = A - \bar{A}$ and $\Delta_{B} = B  - \bar{B}$, with $\Delta_A \in \mathcal{A}_p$ and $\Delta_B \in \mathcal{B}_q$,
\begin{equation} \label{eq:goal}
     \inf_{\substack{\Delta_A \in \mathcal{A}_p \\ \Delta_B \in \mathcal{B}_q}} \left\{ g(A,B) - g(\bar{A}, \bar{B}) \right\} > 0 \quad \text{with probability $\to 1$ as } T \to \infty.
\end{equation}

\noindent We begin by analyzing the difference in the objective function. Following an argument analogous to the derivation of \eqref{eq:essential_ineq} in \autoref{thm:unified_consist}, and invoking \Cref{ass:RSC}, we obtain
\begin{equation}\label{eq_ref1}
\begin{aligned}
    g(A,B) - g(\bar{A}, \bar{B})
    & \ge f(A,B) - f(\bar{A}, \bar{B}) + \lambda_A (P_A(A)- P_A(\bar{A})) + \lambda_B (P_B(B)- P_B(\bar{B}))\\
    & \ge \alpha \gamma \kappa_B^2 q \|\Delta_A\|_F^2 + \alpha \gamma \kappa_A^2 p \|\Delta_B\|_F^2 - \lambda_A P_A(\Delta_A) \\
    & \quad - \lambda_B P_B(\Delta_B) + \frac{1}{2} \langle f_A(\bar{A}, \bar{B}) + f_A(\bar{A}, B), \Delta_A \rangle  \\ 
    & \quad + \frac{1}{2}  \langle f_B(\bar{A}, \bar{B}) + f_B(A,\bar{B}), \Delta_B \rangle,
\end{aligned}
\end{equation}
where we used the facts $(P_A(A)- P_A(\bar{A})) \geq -P_A(\Delta_A)$ and $(P_B(B)- P_B(\bar{B})) \geq -P_B(\Delta_B)$, which follow from the sub-additivity property of the penalty function. By the dual norm inequality, we have
\begin{equation}\label{eq_ref2}
\begin{aligned}
    |\langle f_A(\bar{A}, \bar{B}), \Delta_A \rangle| &\le P_A(\Delta_A) P_A^*(f_A(\bar{A}, \bar{B})), \\
    |\langle f_B(\bar{A}, \bar{B}), \Delta_B \rangle| &\le P_B(\Delta_B) P_B^*(f_B(\bar{A}, \bar{B})).
\end{aligned}
\end{equation}
Moreover, from the derivations of \autoref{thm:unified_consist}, it is clear that

\begin{equation}\label{eq_ref3}
\begin{aligned}
    |\langle f_B(A, \bar{B}), \Delta_B \rangle| & = |\langle \frac{1}{T} \sum_t (A X_{t-1} \bar{B}' - X_t)' A X_{t-1}, \Delta_B \rangle|\\
    & \le P_A(\Delta_A) P_B(\Delta_B) \left( P_C^* \left((I \otimes \bar{A}) ( \hat{\Gamma} - \Gamma) (\bar{B}' \otimes I) \right) + P_C^*(\hat{\Xi}) \right)\\
    & \qquad + P_A(\Delta_A) P_B(\Delta_B) P_C^*\left((I \otimes \bar{A}) \Gamma (\bar{B}' \otimes I) \right)\\
    & \qquad + \|\Delta_A\|_F^2 P_B(\Delta_B) \max_{\substack{u, v \in \mathbb{R}^p\\\|u\| = \|v\| = 1}} P_B^*((I \otimes u') \hat{\Gamma} (\bar{B}' \otimes v))\\
    & \qquad + P_B(\Delta_B) P_B^*(f_B(\bar{A}, \bar{B})).
\end{aligned}
\end{equation}

Analogously,
\begin{equation}\label{eq_ref4}
\begin{aligned}
    |\langle f_A(\bar{A}, B), \Delta_A \rangle| & \le P_A(\Delta_A) P_B(\Delta_B) \left( P_C^* \left((I \otimes \bar{A}) (\hat{\Gamma} - \Gamma) (\bar{B}' \otimes I) \right) + P_C^*(\hat{\Xi}) \right)\\
    & \qquad + P_A(\Delta_A) P_B(\Delta_B) P_C^*\left((I \otimes \bar{A}) \Gamma (\bar{B}' \otimes I) \right)\\
    & \qquad + \|\Delta_B\|_F^2 P_A(\Delta_A) \max_{\substack{u, v \in \mathbb{R}^q\\\|u\| = \|v\| = 1}} P_A^*((u' \otimes \bar{A}) \hat{\Gamma} (v \otimes I))\\
    & \qquad + P_A(\Delta_A) P_A^*(f_A(\bar{A}, \bar{B})).
\end{aligned}
\end{equation}

Next, select $\lambda_A$ and $\lambda_B$ exactly as in \autoref{thm:unified_consist}. In particular, it follows that for $\lambda_A$,
\begin{equation}\label{eq_ref5}
\begin{aligned}
      \lambda_A & \ge P_A^*(f_A(\bar{A}, \bar{B})) + \frac{\|\Delta_B\|_F^2}{2} \max_{\substack{u, v \in \mathbb{R}^q\\\|u\| = \|v\| = 1}} P_A^*((u' \otimes \bar{A}) \hat{\Gamma} (v \otimes I))\\
    & \qquad +  \frac{P_B(\Delta_B)}{2} \left( P_C^*(\hat{\Xi}) + P_C^*((I \otimes \bar{A}) (\hat{\Gamma} - \Gamma) (\bar{B}' \otimes I)) + P_C^*((I \otimes \bar{A}) \Gamma (\bar{B}' \otimes I)) \right),\\
\end{aligned}
\end{equation}
and for $\lambda_B$, we have
\begin{equation}\label{eq_ref6}
\begin{aligned}
      \lambda_B & \ge P_B^*(f_B(\bar{A}, \bar{B})) + \frac{\|\Delta_A\|_F^2}{2} \max_{\substack{u, v \in \mathbb{R}^p\\\|u\| = \|v\| = 1}} P_B^*((I \otimes u') \hat{\Gamma} (\bar{B}' \otimes v))\\
    & \qquad +  \frac{P_A(\Delta_A)}{2} \left( P_C^*(\hat{\Xi}) + P_C^*((I \otimes \bar{A}) (\hat{\Gamma} - \Gamma) (\bar{B}' \otimes I)) + P_C^*((I \otimes \bar{A}) \Gamma (\bar{B}' \otimes I)) \right),\\
\end{aligned}
\end{equation}

Plugging \eqref{eq_ref2}--\eqref{eq_ref6} into \eqref{eq_ref1}, it follows that
\begingroup
\allowdisplaybreaks
\begin{equation}
\begin{aligned}\label{eq_ref7}
    g(A, B) - g(\bar{A}, \bar{B}) \ge  &\alpha \gamma \kappa_B^2 q \|\Delta_A\|_F^2 + \alpha \gamma \kappa_A^2 p \|\Delta_B\|_F^2 \\
    & - 2 P_A(\Delta_A) P_A^*(f_A(\bar{A}, \bar{B})) - 2 P_B(\Delta_B) P_B^*(f_B(\bar{A}, \bar{B})) \\
    & - P_A(\Delta_A) P_B(\Delta_B) \left( P_C^*(\hat{\Xi}) + P_C^*((I \otimes \bar{A}) (\hat{\Gamma} - \Gamma) (\bar{B}' \otimes I)) \right) \\
    & - P_A(\Delta_A) P_B(\Delta_B) P_C^*((I \otimes \bar{A}) \Gamma (\bar{B}' \otimes I))\\
    & - \|\Delta_A\|_F^2 P_B(\Delta_B) \max_{\substack{u, v \in \mathbb{R}^p\\\|u\| = \|v\| = 1}} P_B^*((I \otimes u') \hat{\Gamma} (\bar{B}' \otimes v))\\
    & - \|\Delta_B\|_F^2 P_A(\Delta_A) \max_{\substack{u, v \in \mathbb{R}^q\\\|u\| = \|v\| = 1}} P_A^*((u' \otimes \bar{A}) \hat{\Gamma} (v \otimes I)).
\end{aligned}
\end{equation}
\endgroup

\noindent Applying the inequalities $P_A(\Delta_A) \le \sqrt{2} \Psi_A \|\Delta_A\|_F$ and $P_B(\Delta_B) \le \sqrt{2} \Psi_B \|\Delta_B\|_F$, it is not difficult to verify that \eqref{eq_ref7} can be lower bounded entirely by terms consisting of $\Psi_A$, $\Psi_B$, $\|\Delta_A\|_F\|\Delta_B\|_F$, $\|\Delta_A\|_F^2$, and $\|\Delta_B\|_F^2$. Recall that we are only interested in values of $\Delta_A$ and $\Delta_B$ such that $\Delta_A \in \mathcal{A}_p$ and $\Delta_B \in \mathcal{B}_q$. Using these facts, and substituting the exact expressions of $\Delta_A$ and $\Delta_B$ from these spaces, together with the inequalities  \eqref{eq_sparse}--\eqref{eq_sparse1} from \autoref{cor:sparse} (using \autoref{ass:stationary}, \autoref{ass:parspace}, \autoref{ass:bound_const}, and \autoref{ass:inco}), it is not difficult to check that, with probability $1 - c_1 \exp(-c_2 \log(pq))$ (where $c_1$ and $c_2$ are some positive constants),
\begin{align}\label{eq_ref8}
    g(A, B) - g(\bar{A}, \bar{B}) &\ge \frac{\phi^2}{\alpha \gamma} \Big[ C^2 \delta_A^2 + C^2 \delta_B^2 \\
    &\quad - C^2 \left( \sum_{i=1}^{5} K_{i,n}^{A,B} \right) \delta_A \delta_B - C K_{6}^{A,B} \delta_A^2-C K_{7}^{A,B} \delta_B^2 \Big],
\end{align}
where $\delta_A = \sqrt{\frac{\Psi_A^2 \log(pq)}{T}}$ and $\delta_B = \sqrt{\frac{\Psi_B^2 \log(pq)}{T}}$. In the above expression, we define three sequences $K_{1,n}^{A,B}, \dots, K_{3,n}^{A,B}$, each of order $O(\sqrt{\frac{\Psi_A^2 \Psi_B^2 \phi^2 \log(pq)}{T \alpha^2 \gamma^2}})$, and two sequences $K_{4,n}^{A,B}$ and $K_{5,n}^{A,B}$, each of order $O(\sqrt{\frac{\Psi_A^2 \Psi_B^2 }{p^2q^2}})$ (where all ordering constants depend only on $\alpha,\eta,\gamma$, and $\kappa$). Finally, $K_{6}^{A,B}$ and $K_{7}^{A,B}$ are constants depending only on $\alpha,\eta,\gamma$, and $\kappa$. Next, using the fact that for any $a$ and $b$, $ab \le \frac{a^2 + b^2}{2}$, it follows that
\begin{align}\label{eq_ref9}
     \inf_{\substack{\Delta_A \in \mathcal{A}_p \\ \Delta_B \in \mathcal{B}_q}} \{ g(A, B) - g(\bar{A}, \bar{B}) \} &\ge \frac{\phi^2}{\alpha \gamma} \left[ \frac{C^2 \delta_A^2}{2} \left( 1 - \sum_{i=1}^{5} K_{i,n}^{A,B} \right) + \frac{C^2 \delta_B^2}{2} \left( 1 - \sum_{i=1}^{5} K_{i,n}^{A,B} \right) \right.\notag  \\
    &\quad  \left.  + \frac{C}{2} \delta_A^2 (C - 2K_6^{A,B}) + \frac{C}{2} \delta_B^2 (C - 2K_7^{A,B}) \right].
\end{align}

\noindent Recall the assumption that $T \alpha^2 \gamma^2 \min(p, q) >> \Psi_A^2 \Psi_B^2 \phi^2 \log(pq)$,  $\Psi_A^2 << p^2$, $\Psi_B^2 << q^2$ and $T \succsim \log(pq)$ with $\Psi_A \in \{\sqrt{s_A}, \sqrt{m_A g_A}\}$ and $\Psi_B \in \{\sqrt{s_B}, \sqrt{m_B g_B}\}$ depending on whether the setting is sparse or group sparse, respectively.  Hence, $\sum_{i=1}^{5} K_{i,n}^{A,B} \to 0$ as $n \to \infty$. Consequently, for sufficiently large choices of $T$ and $C$, it follows that with probability at least $1 - c_1 \exp(-c_2 \log(pq))$,
\begin{equation}\label{eq_ref10}
    \inf_{\substack{\Delta_A \in \mathcal{A}_p \\ \Delta_B \in \mathcal{B}_q}} \{ g(A, B) - g(\bar{A}, \bar{B}) \} > 0,
\end{equation}
which concludes the proof of the Lemma.

\subsection{Proof of \autoref{lem:low_rank_oracle}}

Let $C > 0$ be a constant to be specified later. For $\Psi_A = \sqrt{r_A}$ and $\Psi_B = \sqrt{r_B}$, define the spaces $\mathcal{A}_p$ and $\mathcal{B}_q$ as follows:
\begin{align*}
    \mathcal{A}_p &:= \left\{ M \in \mathbb{R}^{p \times p} \mid \|M\|_F = \frac{C\phi}{\alpha \gamma}\sqrt{\frac{p\Psi_A^2}{qT\kappa_B^2}} \right\}, \\
    \mathcal{B}_q &:= \left\{ N \in \mathbb{R}^{q \times q} \mid \|N\|_F = \frac{C\phi}{\alpha \gamma} \sqrt{ \frac{q\Psi_B^2}{pT\kappa_A^2}} \right\}.
\end{align*}
Again, following \cite{Fan01122001}, it is sufficient to show for $\Delta_A = A - \bar{A}$ and $\Delta_{B} = B  - \bar{B}$, with $\Delta_A \in \mathcal{A}_p$ and $\Delta_B \in \mathcal{B}_q$,
\begin{equation} \label{eq:goal}
     \inf_{\substack{\Delta_A \in \mathcal{A}_p \\ \Delta_B \in \mathcal{B}_q}} \left\{ g(A,B) - g(\bar{A}, \bar{B}) \right\} > 0 \quad \text{with probability $\to 1$ as } T \to \infty.
\end{equation}

\noindent Note that, by analogously manipulating the quantity $g(A,B) - g(\bar{A}, \bar{B})$ as in \eqref{eq_ref1}--\eqref{eq_ref8} (since these steps are generic to any penalty function as long as it is sub-additive and decomposable), together with inequalities such as \eqref{eq_lowrank}--\eqref{eq_lowrank1} from \autoref{cor:low_rank} (using \autoref{ass:stationary}, \autoref{ass:parspace}, and \autoref{ass:bound_const}), we can write
\begin{align*}
    g(A, B) - g(\bar{A}, \bar{B}) &\ge \frac{\phi^2}{\alpha \gamma} \Big[ C^2 \delta_A^2 + C^2 \delta_B^2 \\
    &\quad - C^2 \left( \sum_{i=1}^{5} K_{i,n}^{A,B} \right) \delta_A \delta_B - C K_{6}^{A,B} \delta_A^2-C K_{7}^{A,B} \delta_B^2 \Big],
\end{align*}
where $\delta_A = \sqrt{\frac{p\Psi_A^2}{T}}$ and $\delta_B = \sqrt{\frac{q\Psi_B^2}{T}}$. We define three sequences $K_{1,n}^{A,B}, \cdots, K_{3,n}^{A,B}$, each of order $O\left(\sqrt{\frac{\Psi_A^2 \Psi_B^2 \phi^2 (p+q)}{T \alpha^2 \gamma^2}}\right)$, and two sequences $K_{4,n}^{A,B}$ and $K_{5,n}^{A,B}$, each of order $O(\sqrt{\frac{\Psi_A^2 \Psi_B^2 }{pq}})$ (where all ordering constants depend only on $\alpha,\eta,\gamma$, and $\kappa$). Finally, $K_{6}^{A,B}$ and $K_{7}^{A,B}$ are constants depending only on $\alpha,\eta,\gamma$, and $\kappa$. The proof then follows as in \eqref{eq_ref9}--\eqref{eq_ref10} by recalling the assumptions that $T \alpha^2 \gamma^2 \min(p, q) >> \Psi_A^2 \Psi_B^2 \phi^2 (p+q)$, $\Psi_A^2 << p$, $\Psi_B^2 << q$, and $T \succsim p + q$, with $\Psi_A = \sqrt{r_A}$ and $\Psi_B = \sqrt{r_B}$. We omit the remaining steps since they are virtually identical to those in \autoref{lem:sparse_oracle}.

\subsection{Proof of \autoref{lem:mixed_oracle}}

Let $C > 0$ be a constant to be specified later. Depending on whether $\Psi_A = \sqrt{s_A}$ (sparse) or $\sqrt{m_A g_A}$ (group-sparse) and $\Psi_B = \sqrt{r_B}$, define the spaces $\mathcal{A}_p$ and $\mathcal{B}_q$ as follows:
\begin{align*}
    \mathcal{A}_p &:= \left\{ M \in \mathbb{R}^{p \times p} \mid \|M\|_F = \frac{C\phi}{\alpha \gamma}\sqrt{\frac{\Psi_A^2\log(pq)}{qT\kappa_B^2}} \right\}, \\
    \mathcal{B}_q &:= \left\{ N \in \mathbb{R}^{q \times q} \mid \|N\|_F = \frac{C\phi}{\alpha \gamma} \sqrt{ \frac{q\Psi_B^2}{pT\kappa_A^2}} \right\}.
\end{align*}
Following \cite{Fan01122001}, it is sufficient to show that for $\Delta_A = A - \bar{A}$ and $\Delta_{B} = B  - \bar{B}$, with $\Delta_A \in \mathcal{A}_p$ and $\Delta_B \in \mathcal{B}_q$,
\begin{equation} \label{eq:goal}
     \inf_{\substack{\Delta_A \in \mathcal{A}_p \\ \Delta_B \in \mathcal{B}_q}} \left\{ g(A,B) - g(\bar{A}, \bar{B}) \right\} > 0 \quad \text{with probability $\to 1$ as } T \to \infty.
\end{equation}

\noindent Note that, by manipulating the quantity $g(A,B) - g(\bar{A}, \bar{B})$ similarly as in \eqref{eq_ref1}--\eqref{eq_ref8} (since these steps are generic to any penalty function as long as it is sub-additive and decomposable), together with identities such as \eqref{eq_mixed}--\eqref{eq_mixed1} from \autoref{cor:mixed} (using \autoref{ass:stationary}, \autoref{ass:parspace}, \autoref{ass:bound_const}, and \autoref{ass:inco_mixed}), we can write
\begin{align*}
    g(A, B) - g(\bar{A}, \bar{B}) &\ge \frac{\phi^2}{\alpha \gamma} \Big[ C^2 \delta_A^2 + C^2 \delta_B^2 \\
    &\quad - C^2 \left( \sum_{i=1}^{5} K_{i,n}^{A,B} \right) \delta_A \delta_B - C K_{6}^{A,B} \delta_A^2-C K_{7}^{A,B} \delta_B^2 \Big],
\end{align*}
where $\delta_A = \sqrt{\frac{\Psi_A^2\log(pq)}{T}}$ and $\delta_B = \sqrt{\frac{q\Psi_B^2}{T}}$. We define three sequences $K_{1,n}^{A,B}, \cdots, K_{3,n}^{A,B}$, each of order $O(\sqrt{\frac{\Psi_A^2 \Psi_B^2 \phi^2 (\log(pq)+q)}{T \alpha^2 \gamma^2}})$, and two sequences $K_{4,n}^{A,B}$ and $K_{5,n}^{A,B}$, each of order $O(\sqrt{\frac{\Psi_A^2 \Psi_B^2 }{p^2q}})$ (where all ordering constants depend only on $\alpha,\eta,\gamma$, and $\kappa$). Finally, $K_{6}^{A,B}$ and $K_{7}^{A,B}$ are constants depending only on $\alpha,\eta,\gamma$, and $\kappa$. The proof then follows as in \eqref{eq_ref9}--\eqref{eq_ref10} by recalling the assumptions that $T \alpha^2 \gamma^2 \min(p, q) >> \Psi_A^2 \Psi_B^2 \phi^2 (\log(pq)+q)$, $\Psi_A^2 << p^2$, $\Psi_B^2 << q$, and $T \succsim (\log(pq)+q)$, with $\Psi_A = \sqrt{s_A}$ (sparse case) or $\sqrt{m_A g_A}$ (group-sparse case) and $\Psi_B = \sqrt{r_B}$. We omit the remaining steps since they are virtually identical to those in \autoref{lem:sparse_oracle} and \autoref{lem:low_rank_oracle}.

\section{Some Additional Technical Results}

\subsection{Imbalanced Dimensions of Matrix Parameters $A$ and $B$}
\label{subsec:unbal}

As a supplement to \autoref{thm:unified_consist}, when $p \not\asymp q$ or one of the dimensions is fixed, a sharper rate can be derived via minor modifications to the proof. Specifically, the corresponding parameter matrix requires weaker regularization to achieve the same high-probability error bound. We formalize and prove this result in the following corollary.

\begin{cor}
Suppose the conditions of \autoref{thm:unified_consist} are satisfied. In the regime where $p \not\asymp q$, we may assume without loss of generality that $p$ is fixed. Then, setting
    \[
    \begin{aligned}
        \lambda_A & \ge P_A^*(f_A(\bar{A}, \bar{B})),\\
        \lambda_B & \ge P_B^*(f_B(\bar{A}, \bar{B})) + \sqrt{\frac{\omega^2 p}{2 \alpha \kappa_B^2 q}} \Psi_A \mathfrak{p}_C,
    \end{aligned}
    \]
    the estimation error satisfies
    \[
    \kappa_B^2 q \|\Delta_A\|_F^2 + \kappa_A^2 p \|\Delta_B\|_F^2 \precsim \underbrace{\frac{4 P_A^*(f_A(\bar{A}, \bar{B}))^2 \Psi^2_A}{\alpha^2 \gamma^2 \kappa_B^2 q} + \frac{4 P_B^*(f_B(\bar{A}, \bar{B}))^2 \Psi^2_B}{\alpha^2 \gamma^2 \kappa_A^2 p}}_{\text{Estimation Error}} + \underbrace{\frac{\omega^2 \Psi_A^2 \Psi_B^2}{2 \alpha \kappa^2 q}  \mathfrak{p}_C^2}_{\text{Optimization Error}}.
    \]
\end{cor}

\begin{proof}
Based on the proof of \Cref{thm:unified_consist}, we observe that
\[
\begin{aligned}
    |\langle \frac{1}{T} \sum_t \bar{B} X_{t-1}' \Delta_A' \Delta_A X_{t-1}, \Delta_B \rangle| & \le \|\Delta_B\|_F^2 \|\Delta_A\|_F \max_{\substack{u, v \in \mathbb{R}^q\\\|u\| = \|v\| = 1}} \|(u' \otimes I) \hat{\Gamma} (v \otimes \bar{A}')\|_F\\
    & \le \sqrt{\frac{\omega^2 p}{\alpha \kappa_B^2 q}} \gamma \kappa_A \sqrt{p} \|\Delta_B\|_F^2\\
    & \le \frac{\omega}{\alpha^{3/2} \kappa \sqrt{q}} \times \alpha \gamma \kappa_A^2 p \|\Delta_B\|_F^2 = o(\alpha \gamma \kappa_A^2 p \|\Delta_B\|_F^2),
\end{aligned}
\]
where the first inequality follows from properties regarding dual norms, the second inequality uses \Cref{ass:bound_const} and the result from \Cref{prop:init_consistent}, and the last step leverages the fact that $1/\sqrt{q} = o(1)$. Then, \eqref{eq:essential_ineq} can be reorganized as:
\[
\begin{aligned}
    & \alpha \gamma \kappa_B^2 q \|\Delta_A\|_F^2 + (1 - o(1))\alpha \gamma \kappa_A^2 p \|\Delta_B\|_F^2 + \lambda_A (P_A(\hat{A}) - P_A(\bar{A})) + \lambda_B (P_B(\hat{B}) - P_B(\bar{B}))\\
    & \quad \le P_A(\Delta_A) P_B(\Delta_B) \left( P_C^* \left((I \otimes \bar{A}) (\hat{\Gamma} - \Gamma) (\bar{B}' \otimes I) \right) + P_C^*(\hat{\Xi}) + P_C^*\left((I \otimes \bar{A}) \Gamma (\bar{B}' \otimes I) \right) \right)\\
    & \quad \quad + P_A(\Delta_A) P_A^*(f_A(\bar{A}, \bar{B})) + P_B(\Delta_B) P_B^*(f_B(\bar{A}, \bar{B})).
\end{aligned}
\]

Then, based on 
\[
\begin{aligned}
    \lambda_A & \ge P_A^*(f_A(\bar{A}, \bar{B})),\\
    \lambda_B & \ge P_B^*(f_B(\bar{A}, \bar{B})) + \sqrt{\frac{\omega^2 p}{2 \alpha \kappa_B^2 q}} \Psi_A \mathfrak{p}_C,
\end{aligned}
\]
an application of the Cauchy-Schwarz inequality yields
\[
\kappa_B^2 q \|\Delta_A\|_F^2 + \kappa_A^2 p \|\Delta_B\|_F^2 \precsim \frac{4 P_A^*(f_A(\bar{A}, \bar{B}))^2 \Psi^2_A}{\alpha^2 \gamma^2 \kappa_B^2 q} + \frac{4 P_B^*(f_B(\bar{A}, \bar{B}))^2 \Psi^2_B}{\alpha^2 \gamma^2 \kappa_A^2 p} + \frac{\omega^2 \Psi_A^2 \Psi_B^2}{2 \alpha \kappa^2 q}  \mathfrak{p}_C^2.
\]
\end{proof}

\subsection{Positive Definite Schur Complement}
\label{subsec:pd_schur}

In this section, we demonstrate that \autoref{ass:hessian} is not merely an ad hoc assumption. Specifically, under more stringent scaling conditions on the dimension
$(T, p, q)$ and with careful control over the associated constants, namely $\alpha$ in \autoref{ass:RSC} and $\eta$ in \autoref{ass:inco}, we establish that the condition in \autoref{ass:hessian} is satisfied with high probability.

\begin{lem}\label{lem:schur_convex}
Suppose that \Cref{ass:stationary,ass:parspace,ass:bound_const,ass:RSC,ass:inco} hold. If the sample size satisfies $T \succsim pq$ and $\eta \le \alpha / 2$, then there exists a constant $\underline{\alpha} > \alpha / 3$ such that, with high probability, the Schur complement of the Hessian of the smooth least-squares objective $f(A, B)$ in \eqref{eq:obj_func} evaluated at $(\bar{A}, \bar{B})$ is  positive definite.
\end{lem}

\begin{proof}
It suffices to prove that for an arbitrary unit vector $v \in \mathbb{R}^{p^2}$, there exists constant $\underline{\alpha} > 0$, such that
\[
v' \bar{H}_{AA} v - v' \bar{H}_{AB} \bar{H}_{BB}^{-1} \bar{H}_{BA} v \ge \underline{\alpha} \gamma \min(\kappa_A^2 p, \kappa_B^2 q).
\]

First, by the RSC condition in \autoref{ass:RSC}, we get
\begin{align}
    v' \bar{H}_{AA} v & \ge \alpha \gamma \kappa_B^2 q,\label{eq:schur_1}\\
v' \bar{H}_{AB} \bar{H}_{BB}^{-1} \bar{H}_{BA} v & \le \frac{1}{\alpha \gamma \kappa_A^2 p} \|\bar{H}_{BA} v\|^2 \le \frac{1}{\alpha \gamma \kappa_A^2 p} \|\bar{H}_{BA}\|^2.\nonumber
\end{align}
Consequently, the problem reduces to bounding the norm of $\bar{H}_{BA} v$.

In particular, we observe that for arbitrary $U \in \mathbb{R}^{p\times p}$ with $\|U\|_F = 1$ and $V \in \mathbb{R}^{q \times q}$ with $\|V\|_F = 1$,
\[
\begin{aligned}
\|\bar{H}_{BA}\| & = \max_{u, v: \|u\| = \|v\|=1} |\frac{1}{T} u'\sum_t \left(X_{t-1} \otimes E_t -  X_{t-1} \bar{B}' \otimes \bar{A} X_{t-1} \mathbf{K}_q \right) v|\\
& \le \max_{u, v: \|u\| = \|v\|=1} |\frac{1}{T} u' \sum_t (X_{t-1} \otimes E_t) v| + \max_{u, v: \|u\| = \|v\|=1} |\frac{1}{T} u' \sum_t (X_{t-1} \bar{B}' \otimes \bar{A} X_{t-1}) v|\\
& \le \max_{U, V: \|U\|_F = \|V\|_F = 1} \langle \hat{\Xi} + (\bar{B} \otimes I_p) (\hat{\Gamma} - \Gamma) (I_q \otimes \bar{A}'), U' \otimes V'\rangle\\
& \qquad + \max_{U, V: \|U\|_F = \|V\|_F = 1} \langle(\bar{B} \otimes I_p) \Gamma (I_q \otimes \bar{A}'), U' \otimes V' \rangle
\end{aligned}
\]

For $T \succsim p q$, it follows from \Cref{ass:parspace} and \Cref{prop:dev_bound} (under \Cref{ass:stationary,ass:bound_const}) that the first term is bounded, with high probability, by $c \phi (\kappa + 1) p q/ \sqrt{T}$ for some constant $c > 0$. The second term, according to \autoref{ass:inco}, is bounded by $\eta \kappa \gamma \sqrt{p q}$. Then,
\begin{equation}\label{eq:schur_2}
    v' \bar{H}_{AB} \bar{H}_{BB}^{-1} \bar{H}_{BA} v \le \frac{2 c^2 \phi^2 (\kappa + 1)^2 p q^2}{\alpha \gamma \kappa_A^2 T} + \frac{2 \eta^2 \gamma \kappa_B^2 q}{\alpha} = \alpha \gamma \kappa_B^2 q \left(\frac{2 c^2 \phi^2 p q}{\alpha^2 T} (\frac{\kappa + 1}{\kappa})^2 + \frac{2\eta^2}{\alpha^2}\right).
\end{equation}

Finally, for $T \succsim pq$ and $\eta \le \alpha / 2$, combining \eqref{eq:schur_1} and \eqref{eq:schur_2} yields
\[
v' \bar{H}_{AA} v - v' \bar{H}_{AB} \bar{H}_{BB}^{-1} \bar{H}_{BA} v \ge \alpha \gamma \kappa_B^2 q - \left(\frac{1}{2} - o(1) \right) \alpha \gamma \kappa_B^2 q = \left(\frac{1}{2} + o(1) \right) \alpha \gamma \kappa_B^2 q.
\]
The condition for the other Schur complement can be derived analogously.
\end{proof}

\section{Extensions: MAR(d) and Related Structures}\label{sec:ext}

In this section, we briefly discuss the methodological extension of the MAR(1) model to a multi-lag setting. Following \citet{chen2021}, we consider the MAR(d) model:
\begin{equation}\label{eq:mar_d}
    X_t = \sum_{i=1}^d A_i X_{t-i} B_i' + E_t,
\end{equation}
with coefficient matrix pairs $\{(A_i,B_i)\}_{i=1}^d$ and noise matrix $E_t$. Mirroring the approach in \autoref{sec2}, structural assumptions—such as sparsity or low-rankness—can be incorporated by imposing separable convex penalty functions on each pair $\{(A_i,B_i)\}_{i=1}^d$.

The initialization step alternates over the $d$ lags, utilizing a best rank-$d$ approximation to solve the multi-term Nearest Kronecker Product problem \citep{cai2022kopa}. The subsequent alternating refinement step reduces to a least-squares optimization using the concatenated regression representations:
\[
    X_t = \mathbf{A}\,\mathfrak{X}_{t-1}^B + E_t = \mathfrak{X}_{t-1}^A\,\mathbf{B}' + E_t,
\]
where $\mathbf{A} = (A_1,\dots,A_d)$, $\mathbf{B} = (B_1,\dots,B_d), \
\mathfrak{X}_{t-1}^A = (A_1 X_{t-1},\cdots,A_d X_{t-d}),\ 
\mathfrak{X}_{t-1}^B = (
X_{t-1} B_1', \cdots, X_{t-d} B_d')'$.
The resulting updates involve blockwise least-squares problems structurally identical to those in the MAR(1) algorithm. Theoretical consistency follows a similar logic provided that the lag order $d$ remains fixed relative to the dimensions $p$ and $q$, a standard and non-restrictive assumption in most practical time-series applications.

\noindent Similar to Assumption~\ref{ass:stationary}, ensuring stability of a MAR($d$) model requires the corresponding vectorized autoregressive process $\{\mathrm{vec}(X_t)\}_{t\geq 1}$ to be stable. Define the matrix polynomial $\mathcal{P}(z) = I_{p_1p_2} - \sum_{i=1}^d (B_i \otimes A_i) z^i$. Stability holds if and only if $\det(\mathcal{P}(z)) \neq 0$ for all $z \in \mathbb{C}$ with $|z|=1$. Since $\rho(B_i \otimes A_i)=\rho(A_i)\rho(B_i)$ for $i=1,\dots,d$, this is equivalent to requiring that all roots of $\det(I_{p_1} - \sum_{i=1}^d A_i z^i)=0$ and $\det(I_{p_2} - \sum_{i=1}^d B_i z^i)=0$ lie outside the unit circle. Equivalently, $\max_{\lambda_A \in \textit{spec}(A(z)),\, \lambda_B \in \textit{spec}(B(z))} |\lambda_A(z)\lambda_B(z)| < 1$, where $A(z) = \sum_{i=1}^d A_i z^i$ and $B(z) = \sum_{i=1}^d B_i z^i$. A sufficient (though not necessary) stability condition is $\sum_{i=1}^d \rho(A_i)\rho(B_i) < 1$.

\medskip

\noindent \citet{chen2021} also considered a multiple-component lag-one MAR(1) model,
\begin{equation}\label{eq:mul_mar_1}
    X_t = \sum_{i=1}^d A_i X_{t-1} B_i' + E_t,
\end{equation}
which can be analyzed in exactly the same manner as the MAR($d$) model using the same concatenated regression representation, with $\mathfrak{X}_{t-1}^A = (A_1 X_{t-1},\cdots,A_d X_{t-1})$ and
$\mathfrak{X}_{t-1}^B =
(X_{t-1} B_1', 
\cdots, 
X_{t-1} B_d')'
$.
 Another related model discussed in \citet{chen2021} is the additive MAR(1) decomposition
\begin{equation}\label{eq:additive_mar}
    X_t = A X_{t-1} + X_{t-1} B' + E_t,
\end{equation}
for which estimation reduces to a single vectorized regression, since 
\[
    \mathrm{vec}(X_t) = \bigl(X_{t-1}' \otimes I,\; I \otimes X_{t-1}\bigr)\beta + \mathrm{vec}(E_t), \quad \text{with} \ \ \beta' = (\mathrm{vec}(A)',\,\mathrm{vec}(B')').
\]
which becomes a standard multivariate lasso regression with respect to $\beta$, amenable to high-dimensional penalization and theoretical guarantees under the usual RSC and deviation bound conditions in \citet{basu2015}.

\end{appendix}

\bibliography{bibliography.bib}

\end{document}